\documentclass[pdflatex,sn-mathphys-num]{sn-jnl}% Math and Physical Sciences Numbered Reference Style

\usepackage{amsmath,amssymb,amsfonts}
\usepackage{algpseudocode}
\usepackage{algorithm}
\usepackage{graphicx}
\usepackage{textcomp} 
\usepackage{url}
\usepackage{tabularx}
\usepackage{pdflscape}
\usepackage{float}

\usepackage{graphicx}

\usepackage[table,xcdraw]{xcolor}

\usepackage{enumitem}
\usepackage{array}
\usepackage{color, colortbl}
\usepackage{multirow}
\usepackage{subfigure}
\usepackage[compatibility=false]{caption}

\usepackage{subcaption}
\usepackage{longtable}
\usepackage[% 
]{pdfcomment}

\usepackage{soul} 
\usepackage{booktabs}
\usepackage{makecell}
\usepackage{hyperref}
\usepackage[numbers,sort&compress]{natbib}

\usepackage{diagbox}

\usepackage{pifont}
\usepackage{afterpage}
\usepackage{bm}

\usepackage{booktabs,makecell,siunitx,pifont,url}
\newcolumntype{Y}{>{\raggedright\arraybackslash}X}
\usepackage[numbers,sort&compress]{natbib}

\usepackage{amsthm}%
\usepackage{mathrsfs}%
\usepackage[title]{appendix}%
\usepackage{manyfoot}%
\usepackage{algorithmicx}%
\usepackage{listings}%
\theoremstyle{thmstyleone}%
\theoremstyle{thmstyletwo}%

\theoremstyle{thmstylethree}%

\begin{document}

\title[Article Title]{HikmaTech: AI-Driven University of the Future Model for Autonomous Knowledge Institutions}


\author[1]{\fnm{Zain Ul Abideen} \sur{Tariq}}\email{ztariq@hbku.edu.qa}

\author[1]{\fnm{Mahmood} \sur{Alzubaidi}}\email{malzubaidi@hbku.edu.qa}
\equalcont{These authors contributed equally to this work.}

\author[1]{\fnm{Uzair} \sur{Shah}}\email{ushah@hbku.edu.qa}
\equalcont{These authors contributed equally to this work.}

\author[1]{\fnm{Muhammet} \sur{Hevesli}}\email{mhevesli@hbku.edu.qa}
\equalcont{These authors contributed equally to this work.}

\author[1]{\fnm{Ahmed} \sur{Sheikh}}\email{ahaw90120@hbku.edu.qa}
\equalcont{These authors contributed equally to this work.}

\author[2]{\fnm{Abdullah} \sur{Abunada}}\email{eng.a.abunada@gmail.com}
\equalcont{These authors contributed equally to this work.}

\author[1]{\fnm{Marco} \sur{Agus}}\email{MAgus@hbku.edu.qa}
\equalcont{These authors contributed equally to this work.}

\author*[1]{\fnm{Mowafa} \sur{Househ}}\email{mhouseh@hbku.edu.qa}
\equalcont{These authors contributed equally to this work.}

\affil[1]{\orgdiv{College of Science and Engineering}, \orgname{Hamad Bin Khalifa University}, \orgaddress{\city{Doha}, \country{Qatar}}}

\affil[2]{\orgname{University of Palestine}, \orgaddress{\city{Gaza}, \country{Palestine}}}


\abstract{The prevailing university model, built on centralized administrative authority, multi-step publication cycles, and degree-based credentialing, was designed for conditions in which information was scarce and moved slowly. It now aligns poorly with distributed, high-velocity knowledge production. This paper presents HikmaTech, an AI-enabled education and knowledge-production framework that allows individuals and small organizations to operate as Autonomous Knowledge Institutions. The framework combines an AI-orchestrated scholarly pipeline, covering structured manuscript development, peer review, revision, source verification, and dissemination through short-cycle conferencing, with AI Digital Object Identifiers (AIDOIs), a machine-readable repository format in which records remain updatable after release. AI agents perform institutional functions such as research design, drafting, validation, and coordination, while human participants retain intellectual direction, ethical oversight, and normative governance. Initial deployments reduced conference cycles from months to weeks, automated workflows that previously required manual administration, and produced authorship traceability sufficient to attribute individual claims, addressing documented concerns about authenticity, hallucination, and research integrity in generative AI systems. By distributing institutional authority and placing verification inside the production process itself, HikmaTech experiment relocates scholarly legitimacy from accreditation to demonstrable contribution, giving a scalable, governance-aware model for AI-enabled higher education that operates alongside established university structures rather than depending on them.}




\maketitle

\section{Introduction}

The modern university has historically served as the primary institution for knowledge production, validation, and dissemination. Emerging from medieval scholastic traditions and formalized through the Humboldtian research model \cite{bongaerts2022humboldtian}, universities consolidated intellectual authority within geographically bounded and bureaucratically governed structures. However, rapid advances in digital infrastructure, artificial intelligence (AI), and distributed collaboration platforms are challenging the structural assumptions upon which centralized academic institutions were built. This paper introduces \textit{HikmaTech} as an AI-driven university model that redesigns the university as programmable infrastructure rather than a fixed organizational entity. By integrating AI orchestration, source tracking, and decentralized governance mechanisms, HikmaTech proposes a scalable framework for Autonomous Knowledge Institutions (AKIs).

\subsection{The Structural Limits of the Centralized University}

The Humboldtian model of the university \cite{bongaerts2022humboldtian} emphasized fusion of research and teaching under institutional autonomy and academic freedom \cite{ash2006bachelor}. However, over time, with consolidation, administrative expansion, and performance metrics, have transformed universities into bureaucratic systems characterized by administrative growth and incentive distortions \cite{hogan2013fall, bauerlein2011academically}. Contemporary universities increasingly operate under audit cultures, publication pressure, and funding competition that often prioritize metrics over intellectual depth \cite{raudino2019tyranny}. 

Moreover, centralized accreditation and degree-granting monopolies limit intellectual legitimacy to institutionally affiliated scholars. This concentration of intellectual authority restricts participation from distributed researchers and independent innovators. As knowledge production becomes globally networked and computationally augmented, centralized governance models face structural friction in scaling transparency, responsiveness, and verification.

\subsection{Acceleration Crisis in Knowledge Production}

Scientific output is growing exponentially, yet evaluation, peer review, and dissemination mechanisms remain constrained by human processing limits \cite{bornmann2012growth}. The number of published papers doubles approximately every 9 to 12 years, creating information overload and increasing challenges with replication and verification. The serious concerns regarding reproducibility and reliability of research further complicate the integrity of the scholarly record \cite{baker20161}. 

The acceleration enabled by digital tools has not been matched by equivalent innovation in institutional design. While preprint servers and open-access platforms reduce dissemination friction, they do not fundamentally restructure authorship verification, source tracking, or automated validation mechanisms. The result is a systemic lag between knowledge generation capacity and institutional validation processes.

\subsection{AI as Institutional Infrastructure}

Recent advances in Large Language Models (LLMs) and generative AI systems demonstrate advanced capabilities in drafting, summarizing, reviewing, revising, and synthesizing scientific knowledge \cite{bornmann2012growth}. AI systems are increasingly getting embedded in research workflows, from literature search to hypothesis development and automated code generation. However, current applications treat AI as a smart assistant rather than institutional infrastructure.

Platform theory suggests that digital infrastructures can reorganize industries by redefining coordination and governance mechanisms \cite{srnicek2017platform}. If AI systems are treated not merely as productivity tools but as programmable agents, capable of orchestrating structured workflows, source tracking, and enforcing verification checkpoints, they can redefine the structural architecture of knowledge institutions. 

HikmaTech operationalizes this shift by integrating AI-driven manuscript generation, peer review automation, revision cycles, and source tracking or provenance layers into a unified framework. In this model, AI functions equivalently like institutional staff, while human actors provide intellectual direction, ethical oversight, and normative governance.

\subsection{Research Questions and Contributions}

This paper addresses the following research questions:

\begin{enumerate}
    \item Can artificial intelligence function as institutional infrastructure rather than merely an assistant tool?
    \item What architectural components are required to establish Autonomous Knowledge Institutions (AKIs)?
    \item How can source tracking, authorship attribution, and verification mechanisms be integrated with AI-native scholarly pipelines?
    \item What governance and economic implications arise from decentralizing intellectual authority?
\end{enumerate}

The primary contributions of this work are threefold. First, it introduces the HikmaTech model as a formal institutional architecture for AI-driven knowledge production. Second, it defines the concept of Autonomous Knowledge Institutions (AKI) and articulates their operational framework. Third, it proposes a provenance-aware knowledge verification layer that integrates AI orchestration with lineage tracking to address emerging authorship and integrity challenges in the generative AI era.

\section{Historical Evolution of Knowledge Institutions}

\subsection{\textit{Bayt al-Hikma} and Scholar-Centric Models}

Early large-scale knowledge institutions were not bureaucratic universities but scholar-centric networks organized around patronage and intellectual merit. The \textit{Bayt al-Hikma} (House of Wisdom) in Abbasid Baghdad (8th–10th centuries) functioned as a center for translation, research, and scholarly collaboration rather than a degree-granting authority \cite{gutas2012greek, saliba2009islamic}. Knowledge production was organized around scholars, manuscripts, and intellectual circles, supported by state patronage but not constrained by formal accreditation systems. Authority derived from mastery, contribution, and scholarly recognition rather than institutional certification. This decentralized and manuscript-based academic model enabled cross-cultural transmission of Greek, Persian, and Indian sciences into the Islamic intellectual tradition and later into Europe.

\subsection{The Madrassah and Institutional Formalization}

Between the 11th and 14th centuries, the \textit{Madrasah} system introduced greater institutional formalization into Islamic education. \textit{Madrassahs} such as the \textit{Nizamiyya} institutions established endowed teaching positions, structured curricula, and recognized scholarly authority through \textit{ijazah} (certification) systems \cite{daniel1984rise}. While still scholar-centered, these institutions formalized knowledge transmission through endowed infrastructure and legal-religious frameworks. The \textit{Madrasah} model institutionalized pedagogy without creating a centralized university bureaucracy comparable to later European systems. Authority remained tied to chains of transmission and recognized scholarly competence rather than abstract institutional branding.

\subsection{The Humboldtian Research University}

The modern university emerged in 19th-century Europe, particularly through the Humboldtian reforms in Prussia, which integrated research and teaching under state-supported autonomy \cite{ash2006bachelor}. The University of Berlin, founded in  1810, became the prototype of the research university, emphasizing Wissenschaft i.e., systematic knowledge production, as a core mission. This model diffused globally and became the dominant framework for higher education in Europe and North America \cite{clark2000places}. It centralized intellectual authority within accredited institutions, linking knowledge production to formal degree systems and professionalized faculty roles.

\subsection{Universalization and Bureaucratization}

In the 20th century, higher education underwent rapid universalization, expanding access to millions of students worldwide. This transformation increased administrative complexity, managerial oversight, and performance measurement systems \cite{trow1973problems}. Universities increasingly adopted corporate governance structures, audit cultures, and metric-driven evaluation regimes \cite{hogan2013fall, raudino2019tyranny}. While universalization democratized access, it also introduced bureaucratic growth and incentive distortions, sometimes prioritizing measurable outputs over intellectual depth. Institutional legitimacy became increasingly tied to rankings, funding metrics, and accreditation regimes.

\subsection{Digital Platformization of Knowledge}

The 21st century has introduced digital infrastructures that reshape how knowledge is produced and disseminated. Preprint repositories, open-access publishing, and large-scale digital collaboration platforms have reduced distribution friction and globalized participation. Platform theory suggests that digital infrastructures reorganize industries by redefining coordination, governance, and value extraction \cite{srnicek2017platform}. Knowledge production is increasingly mediated by algorithmic systems, search engines, and AI-assisted workflows. However, while dissemination has become decentralized, institutional legitimacy and accreditation remain centralized. This tension between distributed production and centralized validation forms the structural backdrop against which AI-native institutional models, such as HikmaTech, emerge.

\begin{figure*}[h]
  \centering
  \includegraphics[width=\linewidth]{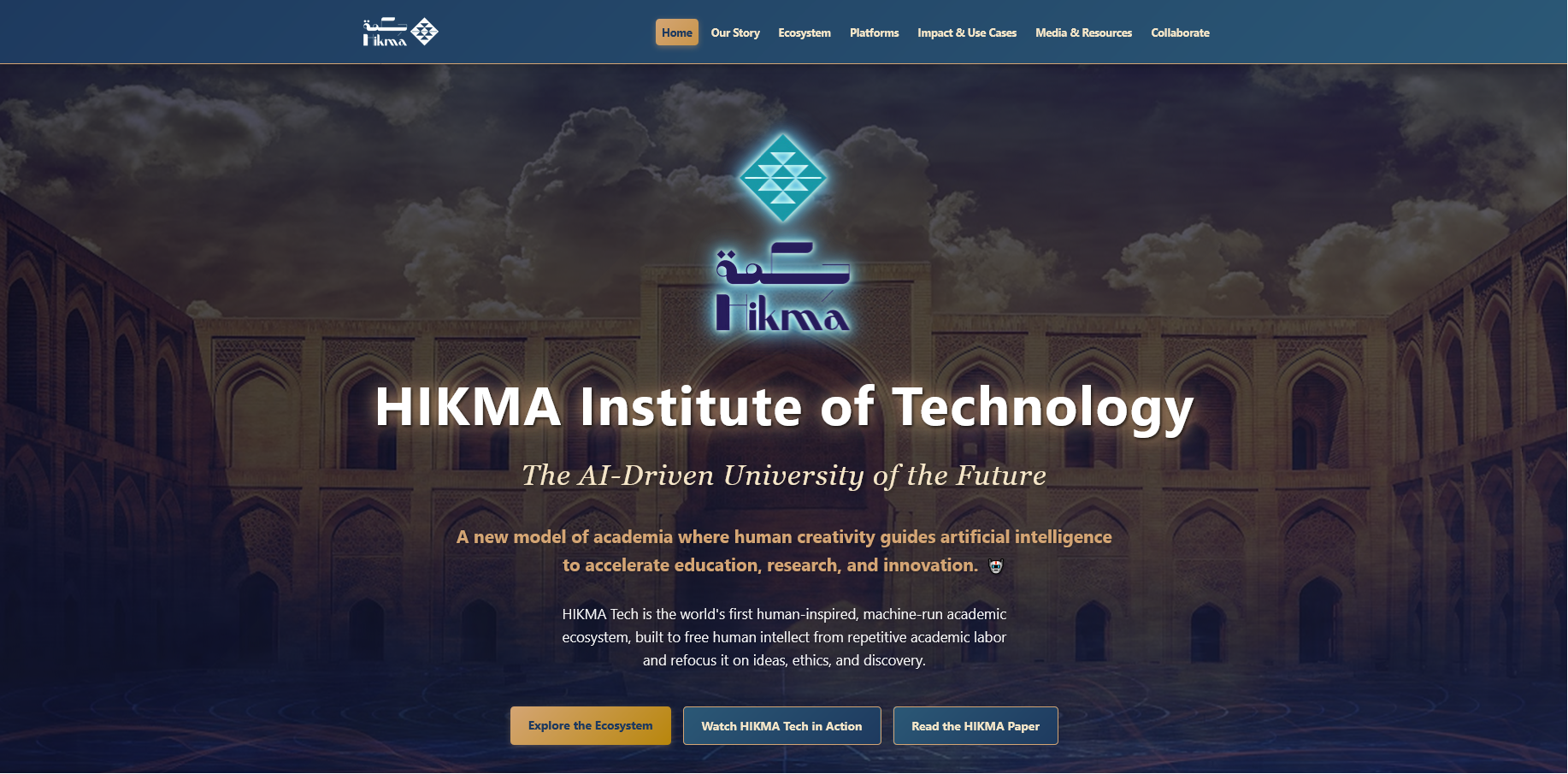}
  \caption{HikmaTech Platform.}
  \label{fig 1:hikmatech platform}
\end{figure*}

\section{Conceptual Foundations of the HikmaTech Model}

\subsection{Decentralized Knowledge as a First Principle}

The concept behind HikmaTech platform, as shown in Figure \ref{fig 1:hikmatech platform}, begins from the premise that knowledge production is increasingly decentralized. Networked digital infrastructures have reduced barriers to participation, enabling distributed collaboration across geographic and institutional boundaries \cite{baca2006wealth}. Open science movements and commons-based peer production demonstrate that intellectual coordination can occur outside traditional hierarchies \cite{brady1993governing}. However, while production has become distributed, validation and accreditation remain centralized within legacy institutions. This asymmetry generates structural inefficiencies and bottlenecks. HikmaTech treats decentralization not merely as a dissemination feature but as a foundational architectural principle: knowledge creation, verification, and governance are embedded into interoperable pipelines rather than confined within institutional walls.

\subsection{human-AI Symbiosis Architecture}

Human–AI collaboration has been conceptualized as a form of augmented intelligence rather than artificial substitution \cite{engelbart2023augmenting}. Contemporary research on human–AI interdependence  demonstrates that hybrid systems frequently outperform either humans or machines operating independently \cite{daugherty2024human}. Large-language models have further expanded the scope of AI-assisted cognition, enabling drafting, summarization, and analytical synthesis at unprecedented scale \cite{bommasani2021opportunities}. The HikmaTech architecture operationalizes this symbiosis by assigning AI systems structured institutional roles; such as workflow orchestration, document generation, and verification checkpoints; while preserving human oversight for intellectual judgment, ethical governance, and normative decision-making. In this configuration, AI functions as programmable institutional infrastructure rather than a standalone author.

\subsection{Autonomous Knowledge Institutions (AKIs)}

Institutional theory emphasizes that legitimacy and authority are socially constructed through norms, rules, and governance frameworks \cite{lott1992institutions}. Historically, universities centralized these mechanisms within accredited entities. HikmaTech introduces the concept of Autonomous Knowledge Institutions (AKIs): distributed, AI-orchestrated entities capable of executing research workflows, validation processes, and dissemination functions without reliance on traditional bureaucratic structures. AKIs extend platform governance models \cite{srnicek2017platform} by embedding verification, provenance tracking, and accountability directly into operational architecture. Rather than replicating institutional hierarchy, AKIs modularize institutional functions—allowing individuals or research collectives to instantiate institution-like capabilities through interoperable AI systems.

\subsection{Knowledge Sovereignty and Intellectual Capital}

The digital economy increasingly treats knowledge as a primary form of capital \cite{drucker2012post}. However, digital infrastructures often concentrate control over knowledge distribution within platform monopolies. Emerging scholarship on digital sovereignty argues for frameworks that preserve autonomy, data governance, and intellectual independence in networked environments \cite{pohle2020digital}. HikmaTech aligns with this perspective by embedding provenance and attribution mechanisms that allow creators to retain traceable intellectual ownership. By anchoring legitimacy in verifiable contribution rather than institutional affiliation, the model reframes intellectual capital as portable, attributable, and cryptographically anchored within distributed systems.

\subsection{Institutional Replacement vs Augmentation}

Debates surrounding technological transformation often distinguish between augmentation and replacement of institutional structures \cite{acemoglu2018artificial}. While many AI applications augment existing academic workflows, HikmaTech explores the possibility of architectural replacement, where core institutional functions (review, validation, archiving, coordination) are reconstituted within AI-native infrastructure. This does not imply elimination of universities, but rather functional reallocation. Legacy institutions may persist as governance anchors or community hubs, yet operational knowledge pipelines can become autonomous, scalable, and distributed. The distinction between augmentation and replacement thus becomes a question of architectural design rather than technological capability.

\section{System Architecture of HikmaTech}

\subsection{AI-Orchestrated Scholarly Pipeline}

\begin{figure*}[h]
  \centering
  \includegraphics[width=\linewidth]{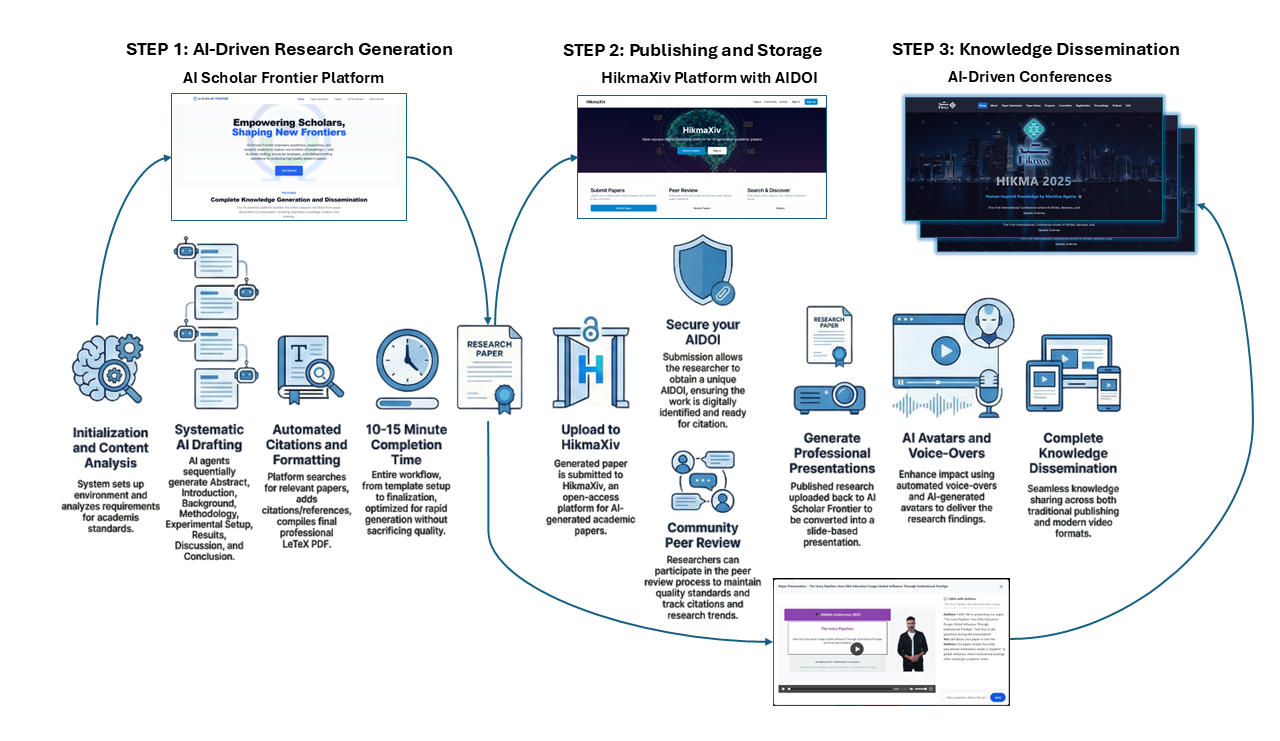}
  \caption{HikmaTech Scholarly Pipeline.}
  \label{fig 2:hikmatech pipeline}
\end{figure*}

\begin{figure*}[h]
  \centering
  \includegraphics[width=\linewidth]{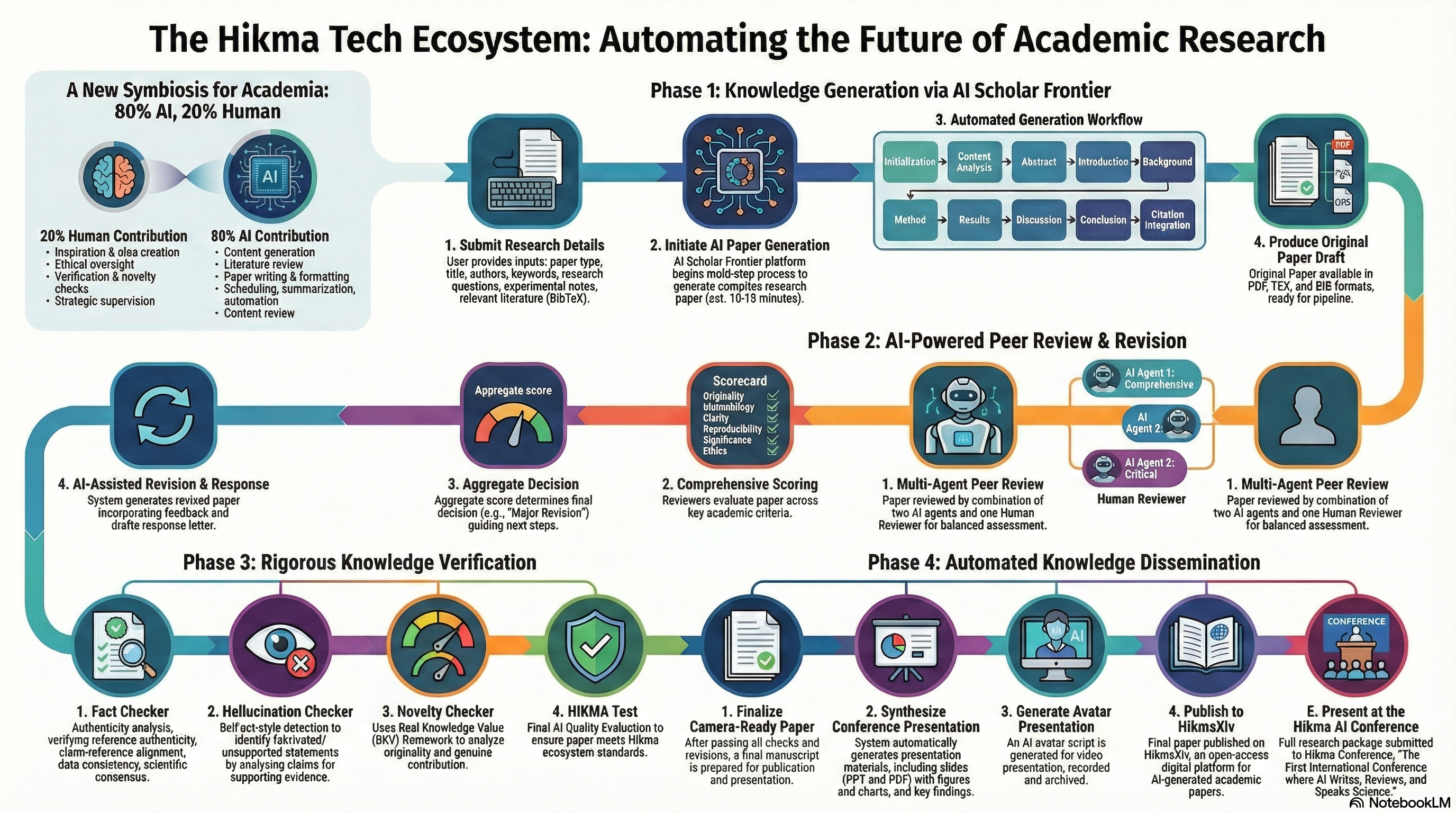}
  \caption{HikmaTech Knowledge Generation and Dissemination Workflow.}
  \label{fig 3: hikmatech pipeline detailed}
\end{figure*}

HikmaTech implements knowledge production through an AI-orchestrated scholarly pipeline that breaks down research workflows into programmable stages as shown in Figure \ref{fig 2:hikmatech pipeline}. Rather than relying on fragmented manual coordination, the system integrates data ingestion, manuscript generation, review, validation, and dissemination into a structured computational architecture as shown in Figure \ref{fig 3: hikmatech pipeline detailed}. This design aligns with emerging research infrastructures that treat scientific workflows as executable pipelines \cite{deelman2018future} and leverages foundation models capable of large-scale synthesis and drafting \cite{bommasani2021opportunities}.

\subsubsection{Dataset Ingestion and Structuring}

The ingestion layer aggregates structured and unstructured data from heterogeneous sources, including datasets, preprints, and bibliographic repositories. Interoperability standards such as FAIR (Findable, Accessible, Interoperable, Reusable) principles guide metadata normalization and machine-readability \cite{wilkinson2016fair}. Automated literature mining and knowledge graph construction techniques enable structured representation of extracted entities and relationships \cite{hogan2021knowledge}. This layer ensures that subsequent AI modules operate on validated, well-indexed corpora.

\subsubsection{Structured Manuscript Generation}

Structured manuscript generation employs Large Language Models to produce section-aware drafts constrained by predefined academic templates. Research on generative AI demonstrates its capacity for summarization, synthesis, and structured reasoning tasks \cite{brown2020language}. To mitigate hallucination risks, generation is grounded in retrieved sources via retrieval-augmented generation (RAG) architectures \cite{lewis2020retrieval}. HikmaTech integrates template constraints and citation verification checkpoints to maintain scholarly coherence and traceability.

\subsubsection{AI-Assisted Peer Review}

AI-assisted peer review functions as a screening and augmentation mechanism rather than a replacement for human evaluation. Automated review tools can detect statistical inconsistencies, plagiarism, and reporting deficiencies \cite{schulz2022future}. Large-scale text analysis systems further enable consistency checking and anomaly detection across submissions. Within HikmaTech, AI modules pre-evaluate methodological rigor and citation integrity before forwarding manuscripts to human reviewers, reducing reviewer burden while preserving intellectual oversight.

\subsubsection{Revision and Validation Cycles}

Iterative revision cycles are orchestrated through structured feedback loops combining AI diagnostics and human commentary. Version-controlled updates ensure that each modification is traceable. Computational reproducibility frameworks support validation by linking manuscripts to executable code and datasets \cite{stodden2016enhancing}. This integration reduces ambiguity in methodological transparency and strengthens reliability.

\subsubsection{Dissemination and Archival}

The dissemination layer integrates with open-access repositories and persistent identifier systems. Digital Object Identifiers (DOIs) provide durable referencing infrastructure \cite{paskin2005digital}. Open archival standards such as OAI-PMH enable interoperable metadata harvesting across repositories \cite{bekaert2005access}. HikmaTech extends these principles through automated publication pipelines that ensure immediate archiving and persistent traceability.

\subsection{Provenance and Verification Layer}

Trust and accountability are embedded into the architecture through a dedicated provenance and verification layer. Provenance research emphasizes the importance of recording data origins, transformations, and authorship in digital systems \cite{belhajjame2013prov}.

\subsubsection{AI Digital Object Identifier (AIDOI)}

The AI Digital Object Identifier (AIDOI) extends the DOI concept by encoding not only document persistence but also AI contribution metadata, workflow lineage, and validation checkpoints. Building upon persistent identifier infrastructure \cite{paskin2005digital}, AIDOI integrates structured attribution schemas aligned with emerging contributor role taxonomies such as CRediT \cite{brand2015beyond}. This approach ensures transparency regarding machine and human participation in scholarly production.

\subsubsection{Cryptographic Lineage Tracking}

Cryptographic hashing and distributed ledger concepts provide tamper-evident tracking of document evolution \cite{narayanan2016bitcoin}. Hash-based integrity verification ensures that each revision state is uniquely identifiable. While full blockchain implementation is optional, cryptographic anchoring mechanisms strengthen trust in authorship and revision histories.

\subsubsection{Version Control and Traceability}

Version control systems, long established in software engineering, provide robust models for collaborative revision tracking \cite{somasundaram2013git}. By applying commit-based versioning to scholarly documents, HikmaTech framework can ensure granular traceability across iterative edits, reviewer inputs, and AI-generated modifications.

\subsection{AI-Native Knowledge Repository}

Unlike traditional static repositories, HikmaTech’s AI-native repository is designed for machine-readable, continuously evolving scholarship.

\subsubsection{Machine-Readable Scholarship}

Machine-readable formats enable automated parsing, semantic indexing, and computational reasoning over scholarly texts. Semantic publishing frameworks enhance structured metadata integration \cite{shotton2009semantic}. This allows AI agents to interact directly with scholarly artifacts beyond PDF-based limitations.

\subsubsection{Dynamic Citation Graphs}

Citation networks function as intellectual maps of scientific influence. Network analysis of citation graphs reveals structural properties of knowledge diffusion \cite{fortunato2018science}. HikmaTech dynamically updates citation graphs as new revisions are published, enabling real-time mapping of intellectual lineage and influence propagation.

\subsubsection{Continuous Scholarly Updating}

Traditional publishing freezes scholarship at a single temporal point. Continuous publishing models, enabled by digital infrastructures, allow iterative updating while preserving historical states \cite{brembs2023replacing}. HikmaTech framework supports living documents that evolve with verified updates, maintaining persistent identifiers for each version.

\subsection{Governance and Ethical Guardrails}

Technological orchestration must be complemented by governance structures that ensure ethical compliance and societal values alignment.

\subsubsection{Human Oversight Layers}

Human oversight is central to trustworthy AI systems. Governance frameworks emphasize meaningful human control in high-stakes decision processes \cite{unesco2022recommendation}. HikmaTech embeds review checkpoints where human experts retain final authority over publication and validation.

\subsubsection{Bias Auditing and Risk Mitigation}

AI systems can propagate bias present in training data. Research highlights risks of representational harm and systematic distortion in large models \cite{bender2021dangers}. Regular bias auditing, dataset transparency, and model evaluation protocols are integrated into the architecture to mitigate these risks.

\subsubsection{Compliance and Regulatory Alignment}

Emerging regulatory frameworks such as the EU AI Act emphasize transparency, accountability, and risk-based classification \cite{EUAIAct2024}. HikmaTech aligns with these principles by embedding audit logs, traceability mechanisms, and explainability checkpoints into system design, ensuring compliance with evolving international AI governance standards.

%*********************************************************
% SECTION V: Autonomous Knowledge InstitutionS FRAMEWORK
%*********************************************************
\section{Autonomous Knowledge Institutions Framework}

The structural limitations of the Humboldtian university model necessitate a paradigm shift in how knowledge is generated, validated, and governed. The HikmaTech architecture operationalizes this shift through the creation of Autonomous Knowledge Institutions (AKIs). This section outlines the conceptual and operational framework of AKIs, detailing how AI-native infrastructure democratizes institutional capacity.

\subsection{Definition and Operational Model}
An Autonomous Knowledge Institution (AKI) is defined as a self-contained, AI-augmented research entity capable of executing the complete lifecycle of scholarly production—from hypothesis generation and data analysis to peer review, publication, and archival—without reliance on traditional university bureaucracy. Operationally, an AKI leverages the HikmaTech platform as its underlying infrastructure. Rather than being defined by physical campuses or state-granted charters, an AKI is defined by its cryptographic identity, its verifiable provenance graph, and its adherence to programmable intellectual protocols. This model shifts the locus of academic legitimacy from historical institutional prestige to real-time, machine-verifiable scholarly output.

\subsection{Individual-to-Institution Transformation}
Historically, the scale of a research endeavor was strictly bounded by the administrative and cognitive bandwidth of the human researchers involved, necessitating large institutional backing for significant scientific output. The AKI framework fundamentally alters this dynamic by enabling an "individual-to-institution" transformation. By offloading literature synthesis, data structuring, formatting, and preliminary compliance checks to AI pipelines, a single researcher or a small independent lab can achieve the operational throughput traditionally associated with an entire university department. This democratization of institutional capacity allows independent scholars, citizen scientists, and researchers in the Global South to bypass traditional gatekeeping mechanisms and participate directly in frontier knowledge production.

\subsection{AI as Institutional Staff}
A core tenet of the AKI framework is the reconceptualization of artificial intelligence. Within HikmaTech, AI transcends the role of a passive software tool (e.g., a word processor or statistical calculator) to function as active "institutional staff." AI agents are assigned specific, structured roles within the scholarly pipeline: an AI-Librarian for dynamic literature mapping, an AI-Methodologist for experimental validation, an AI-Reviewer for simulating peer critique, and an AI-Compliance Officer for ensuring ethical guardrails and provenance tracking. In this human-AI symbiosis, the human researcher is elevated to the role of an intellectual director, providing creative vision, ethical oversight, and normative judgment, while the agentic AI staff executes the high-friction, labor-intensive tasks of academic administration and drafting.

\subsection{Distributed Micro-Universities}
As individuals and small collectives transform into AKIs, they gain the ability to dynamically federate into "distributed micro-universities." Unlike traditional universities, which are rigid and geographically bound, micro-universities are agile, purpose-built networks of AKIs that coalesce around specific global challenges (e.g., pandemic response, climate modeling, or localized humanitarian crises). These distributed networks can utilize HikmaTech's interoperable protocols to share datasets, co-author verified scholarly objects (VSOs), and pool computational resources. Once a specific research objective is achieved, the micro-university can dissolve or reconfigure, offering a highly fluid and responsive alternative to the static departmental silos of legacy academia.

\subsection{Digital and Tokenized Knowledge Economies}
To ensure the financial sustainability of AKIs outside the traditional university endowment model, the framework integrates with digital and tokenized knowledge economies, drawing on principles from Decentralized Science (DeSci). Because HikmaTech packages research into modular, versioned, and compliance-annotated assets (VSOs), these assets can be tokenized and tracked via smart contracts. When an AKI's dataset, provenance graph, or AI-generated dissemination bundle is utilized by downstream consumers (such as industry R\&D, educational platforms, or other AI models for training), micro-transactions automatically route royalties back to the original human creators and infrastructure maintainers. This creates a self-sustaining economic loop that rewards verifiable intellectual contribution rather than mere publication volume.

\section{Trust, Authorship, and Verification in the AI Era}

Large Language Models (LLMs) have acquired significant capabilities in producing texts, particularly in synthesizing literature in a manner that is indistinguishable from human-written work in terms of style, eloquence, and conviction, leading to their widespread use in academic research and scholarly publishing today. This has led to a set of new challenges that current frameworks were not designed to address. 

\subsection{The Generative Authorship Challenge}

The emergence of LLMs such as Claude and ChatGPT presents a complex issue for academic authorship: clarifying authorship when AI generates coherent scholarly writing. LLMs do not have legal standing and are not liable for errors. Consequently, they do not meet criteria like those set by the International Committee of Medical Journal Editors (ICMJE), including significant intellectual contribution, drafting and revision, final approval, and accountability (Akgün, 2025).

In 2022–2023, several research papers listed AI as a named author (Stokel-Walker, 2023), which drew criticism from editors such as Thorp in Science (Thorp, 2023). Thorp stressed that AI lacks the moral responsibility typically demanded of authors and urged mandatory disclosure. This criticism, in turn, sparked consensus among publishers (e.g. Elsevier, Springer) to ban AI co-authorship while permitting limited use of assistants, although the boundaries of ghostwriting remain blurred (Crawford et al., 2026; Lendvai \& Petra, 2026).

The challenge of generative authorship is further complicated by its reliance on transparency rather than a simple denial of AI authorship credit. Scholarly confidence has already been compromised when researchers use language models to generate large portions of papers without disclosure; this blurs the reader’s ability to discern the intellectual contribution of the named authors (BaHammam, 2025a). Moving into 2026, such concerns persist. Surveys have revealed that many authors still skirt disclosure due to fears of stigma or rejection, despite new journal mandates; for example, Elsevier's 2025 guidelines requiring a detailed 'Declaration of Generative AI' before references (BaHammam, 2025b).

\section{Economic Model and Incentive Design}

AI-native knowledge institutions must be designed as \emph{economically self-stabilizing systems}: they should increase knowledge throughput while preserving legitimacy, accountability, and rights protection under rapidly evolving governance regimes \cite{EUAIAct2024,NISTAI6001_2024,ISO42001_2023}. In practice, this means the economic layer cannot be an afterthought; it must be co-designed with traceability, compliance, and auditability because these are precisely the obligations emerging in modern AI governance frameworks \cite{EUAIAct2024,NISTAI6001_2024}. Accordingly, we model HikmaTech as a regulated digital knowledge platform in which pricing, allocation, and incentives are constrained by risk management and transparency requirements \cite{ISO42001_2023,Papagiannidis2025RAIGovernance}.

From a platform-economics perspective, HikmaTech is a multi-sided market connecting (i) creators (AKIs and researchers), (ii) validators (reviewers/oversight entities, including AI-assisted workflows), (iii) consumers (learners, industry, and policy organizations), and (iv) infrastructure providers (compute, storage, provenance, and security) \cite{Peitz2024TwoSided,Angelini2025PlatformInvestment}. Modern analyses of two-sided platforms emphasize that sustainable equilibria depend on governance choices beyond price, including reputation systems, verification regimes, and enforcement mechanisms, which aligns directly with the institutional role envisioned for AKIs \cite{Peitz2024TwoSided,Papagiannidis2025RAIGovernance}.

\begin{figure}[t]
  \centering
  \includegraphics[width=\linewidth]{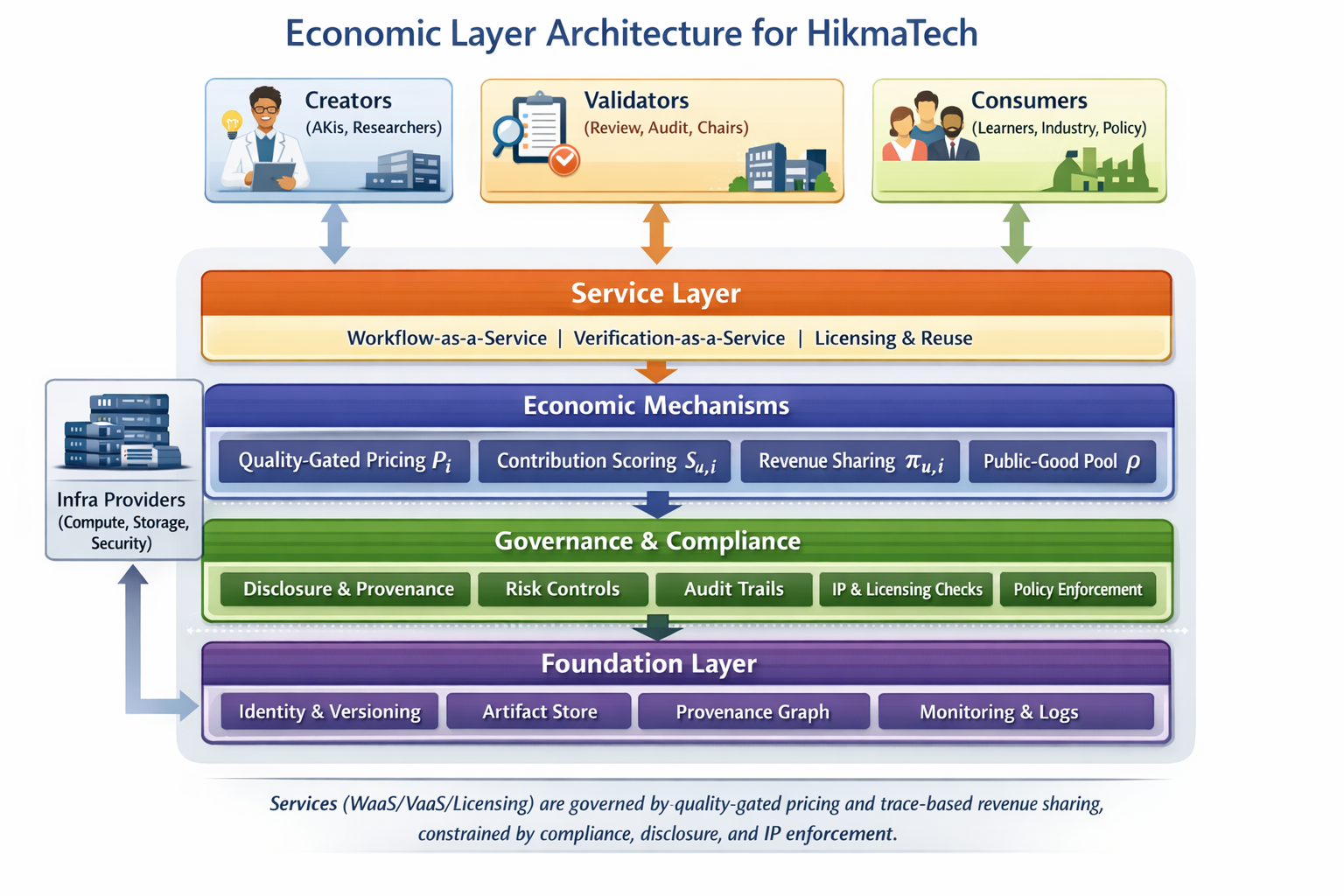}
  \caption{Economic layer architecture of HikmaTech. 
  The service layer (WaaS, VaaS, licensing) is governed by quality-gated pricing and 
  trace-based revenue sharing, constrained by compliance, disclosure, and IP enforcement,    and supported by foundational identity and provenance infrastructure.}
  \label{fig 8: economic layer}
\end{figure}

\subsection{Knowledge Monetization Framework}

The monetization premise is that AI-native scholarship produces \emph{modular, versioned, and compliance-annotated} research objects whose value grows with verifiability and reuse, rather than with sheer output volume \cite{BMJ2024PublisherGuidance,SpringerNaturePolicies}. Recent analyses of publisher policies show rapid convergence toward explicit disclosure constraints on generative AI use (e.g., authorship restrictions and reviewer-use limitations), which implies that "marketable" scholarly artifacts must embed provenance, disclosure, and integrity controls \cite{BMJ2024PublisherGuidance,SpringerNaturePolicies}. Therefore, HikmaTech monetizes not only content but also the \emph{assurance wrapper} around content (audit trails, compliance checks, and exportable documentation) \cite{NISTAI6001_2024,ISO42001_2023}.

We define four monetizable asset classes. \textbf{(i) Verified scholarly objects (VSOs)}: manuscripts plus structured review artifacts, revision histories, and disclosure metadata, designed to satisfy emerging publication and governance expectations \cite{BMJ2024PublisherGuidance,NatureGeosci2024AdaptingAI}. \textbf{(ii) Compliance-cleared dataset registry entries}: dataset cards and usage constraints supporting lawful reuse and traceable lineage \cite{EUAIAct2024,NISTAI6001_2024}. \textbf{(iii) AI-generated dissemination bundles}: slides, narrated talks, interactive summaries, and educational derivatives, which are increasingly central as AI accelerates scientific communication \cite{NatureGeosci2024AdaptingAI,Lancet2024GenAIPublishing}. \textbf{(iv) Provenance graphs}: machine-readable dependency graphs connecting claims, experiments, tools, and contributors, which directly support transparency and audit requirements \cite{NISTAI6001_2024,ISO42001_2023}.

Monetization operates through three channels. First, \emph{Workflow-as-a-Service (WaaS)} sells execution of standardized research pipelines (drafting, checking, structured review, dissemination packaging) to institutions and labs that value time-compressed production \cite{SakanaAIScientist2024,Zhang2025LLMScientificMethod}. Second, \emph{Verification-as-a-Service (VaaS)} sells assurance (risk assessment, disclosure packaging, governance documentation, red-teaming-style checks), reflecting how governance frameworks are increasingly operationalized as processes and controls \cite{NISTAI6001_2024,ISO42001_2023}. Third, \emph{Knowledge licensing} sells controlled downstream reuse (industry training, curriculum, internal R\&D knowledge bases), supported by explicit IP and disclosure constraints \cite{WIPO2024GenAIConversation,EUAIAct2024}.

To avoid incentives for low-quality mass production, pricing should be \emph{quality-adjusted} and \emph{compliance-gated}. Let $i$ index an artifact bundle and define: compute cost $c_i$, governance overhead $g_i$, and a verification score $q_i \in [0,1]$ computed from completeness of disclosure, provenance, and integrity checks (e.g., citations, licenses, reproducibility signals) \cite{NISTAI6001_2024,Papagiannidis2025RAIGovernance}. A simple, interpretable pricing rule is:
\begin{equation}
P_i = P_0 + \alpha c_i + \beta g_i + \gamma q_i \quad \text{subject to } q_i \ge q_{\min},
\end{equation}
where $q_{\min}$ enforces minimum assurance before monetization, consistent with risk-based governance approaches \cite{EUAIAct2024,NISTAI6001_2024}. This shifts the optimization target from "more content" to "more verifiable knowledge," which is essential under tightening publication and regulatory expectations \cite{BMJ2024PublisherGuidance,Lancet2024GenAIPublishing}.

\subsection{AI-Compressed Conference Model}

AI-compressed conferences are best understood as \emph{high-frequency knowledge validation cycles} that trade infrastructure for time: they accelerate drafting, reviewing, and dissemination while preserving traceable artifacts for legitimacy \cite{SakanaAIScientist2024,Zhang2025LLMScientificMethod}. Recent work on autonomous and semi-autonomous research pipelines demonstrates the feasibility of end-to-end production loops (idea $\rightarrow$ experiments $\rightarrow$ paper $\rightarrow$ review simulation) and makes the economic question unavoidable: who pays, who benefits, and how are incentives preserved \cite{SakanaAIScientist2024,SakanaAIScientistV2_2025}. In this model, the conference becomes a \emph{protocol} implemented by an institution-grade platform rather than a one-off event \cite{Peitz2024TwoSided,Papagiannidis2025RAIGovernance}.

Economically, two deployment modes are plausible. \textbf{(1) Institution-sponsored cycles}: universities, consortia, or national labs fund recurring compressed venues as a productivity instrument, particularly where rapid iteration yields strategic advantage \cite{NISTAI6001_2024,ISO42001_2023}. \textbf{(2) Tiered open venues}: baseline dissemination remains open, while premium tiers monetize certification (compliance packages, provenance exports, governance reports) and enhanced dissemination products \cite{BMJ2024PublisherGuidance,Lancet2024GenAIPublishing}. Both models mirror how platform governance and non-price mechanisms (reputation, verification, access control) shape participation in modern digital ecosystems \cite{Peitz2024TwoSided,Angelini2025PlatformInvestment}.

Compression must not dilute credibility; instead, it must \emph{re-encode credibility into auditable structure}. Publisher guidance and scientific commentary emphasize transparent disclosure and integrity controls for generative AI in scholarly workflows, including reviewer constraints and clear limits on AI authorship \cite{BMJ2024PublisherGuidance,SpringerNaturePolicies}. Therefore, AI-compressed conferences require built-in disclosure standards, provenance packaging, and independent oversight checkpoints as first-class economic constraints, not optional add-ons \cite{NISTAI6001_2024,ISO42001_2023}.

\subsection{Platform Economics and Revenue Sharing}

Revenue sharing should reflect a core principle: \emph{pay for verifiable contribution, not for visibility alone}. Contemporary responsible-AI governance literature frames governance as structural, relational, and procedural practices that must be operationalized within organizations, which directly implies that validation, oversight, and compliance work deserve explicit economic recognition \cite{Papagiannidis2025RAIGovernance,ISO42001_2023}. Moreover, empirical and practitioner-facing research in ACM venues shows that real-world generative AI governance involves cross-functional coordination and procedural safeguards, reinforcing the need for incentive design that compensates governance labor \cite{ACMGenAIGovPractitioners2025,ACMGovGenAICreativeWork2025}.

We propose a light, auditable revenue-sharing model grounded in contribution logs. Let $\mathcal{U}_i$ be the set of contributors associated with artifact $i$ (authors, reviewers, auditors, maintainers, chairs). Define contribution components: authorship/creation $A_{u,i}$, validation/review $V_{u,i}$, governance/oversight $G_{u,i}$, and infrastructure/maintenance $I_{u,i}$, each normalized to $[0,1]$ using logged events and evidence attachments \cite{ISO42001_2023,NISTAI6001_2024}. A transparent contribution score is:
\begin{equation}
s_{u,i} = w_A A_{u,i} + w_V V_{u,i} + w_G G_{u,i} + w_I I_{u,i}, \quad w_\cdot \ge 0,\ \sum w_\cdot = 1,
\end{equation}
where weights are governance parameters (e.g., tuned to incentivize reviewing or auditing when these become bottlenecks) \cite{Papagiannidis2025RAIGovernance,ACMGenAIGovPractitioners2025}.

Let $R_i$ be gross revenue from artifact $i$ and $C_i$ be attributable costs (compute, storage, compliance checks). Define net distributable revenue $\tilde{R}_i = \max(R_i - C_i, 0)$. Then the payout to contributor $u$ is:
\begin{equation}
\pi_{u,i} = \tilde{R}_i \cdot \frac{s_{u,i}}{\sum_{v \in \mathcal{U}_i} s_{v,i} + \epsilon},
\end{equation}
with $\epsilon>0$ for numerical stability. This rule is simple enough for IEEE-magazine communication yet expressive enough to include governance and maintenance roles that are central to trustworthy AI operations \cite{NISTAI6001_2024,ISO42001_2023}. For anti-gaming, payout eligibility can be gated by passing governance checks and disclosure completeness, reflecting risk-based compliance requirements \cite{EUAIAct2024,SpringerNaturePolicies}.

To increase fairness under collaboration, HikmaTech can optionally allocate a small fraction $\rho$ of $\tilde{R}_i$ to a \emph{public-good pool} supporting reviewers, red-teamers, and maintainers across the ecosystem:
\begin{equation}
\tilde{R}_i^{\text{pool}} = \rho \tilde{R}_i,\quad \tilde{R}_i^{\text{direct}}=(1-\rho)\tilde{R}_i,
\end{equation}
where pool rewards are distributed by periodic governance decisions tied to verified service records. Such collective financing is consistent with how responsible AI governance is implemented as ongoing organizational practice rather than a one-time certification \cite{Papagiannidis2025RAIGovernance,ISO42001_2023}.

\subsection{Intellectual Property Strategy}

IP strategy must treat generative AI as a \emph{frontier technology} whose outputs implicate authorship norms, licensing compatibility, and downstream reuse constraints. WIPO’s 2024 materials on generative AI emphasize the need for organizations to actively manage IP risks and adopt practical safeguards when deploying GenAI in production workflows \cite{WIPO2024GenAIConversation,WIPONavigatingIP_2024}. In parallel, high-impact medical and scientific publishing venues have explicitly raised the governance stakes for generative AI in scholarly communication, indicating that IP governance must be coupled with disclosure and integrity policy \cite{Lancet2024GenAIPublishing,BMJ2024PublisherGuidance}.

We recommend three licensing modes. \textbf{Open scholarship mode} requires mandatory provenance citation and disclosure packaging for redistribution. \textbf{Dual licensing} supports open non-commercial reuse alongside paid commercial licensing for industry knowledge bases and internal R\&D training. \textbf{Field-of-use licensing} restricts downstream reuse by domain, enabling controlled deployment where regulatory exposure differs across sectors \cite{WIPONavigatingIP_2024,EUAIAct2024}. These modes align with risk-based compliance thinking by binding permissions to explicit contexts of use \cite{NISTAI6001_2024,ISO42001_2023}.

Operationally, each artifact version should bind to an immutable identifier and a machine-readable license/disclosure record, enabling automated checks before export and reuse. This directly supports organizational governance processes emphasized by ISO/IEC 42001 and complements the documentation-oriented posture encouraged by NIST’s GenAI risk profile \cite{ISO42001_2023,NISTAI6001_2024}. The resulting IP layer becomes enforceable-by-construction: licensing, disclosure, and compliance checks travel with the artifact throughout its lifecycle \cite{EUAIAct2024,WIPONavigatingIP_2024}.

\subsection{Scalability and Sustainability Analysis}

Scalability hinges on the marginal cost of producing \emph{verified} knowledge objects, not merely generating text. Governance frameworks explicitly call for lifecycle controls (documentation, monitoring, and continuous improvement), which implies that scaling requires automation of compliance workflows alongside automation of drafting and dissemination \cite{ISO42001_2023,NISTAI6001_2024}. Therefore, the key design objective is to ensure that governance overhead $g_i$ grows sublinearly via reusable templates, automated checks, and tiered verification, while preserving the legitimacy demanded by publishers and regulators \cite{BMJ2024PublisherGuidance,EUAIAct2024}.

We track sustainability using four KPIs: (i) cost per verified artifact $\text{CPA} = \frac{\sum_i (c_i+g_i)}{\sum_i \mathbb{I}[q_i\ge q_{\min}]}$, (ii) time-to-verification (latency from intake to certified export), (iii) integrity yield (fraction passing disclosure/compliance gates), and (iv) reuse rate (licensing activations, citations, and educational adoption). Each KPI is motivated by the fact that governance and disclosure practices are increasingly measurable and enforced, particularly under risk-based frameworks \cite{NISTAI6001_2024,EUAIAct2024}. In addition, publisher policy audits show that disclosure expectations are now widespread and evolving quickly, making integrity yield and documentation quality economically material \cite{BMJ2024PublisherGuidance,SpringerNaturePolicies}.

Finally, HikmaTech sustainability improves under federated deployment: multiple AKIs can operate local pipelines while interoperating through shared governance controls and assurance formats. Responsible AI governance research emphasizes that effective governance is procedural and organizational, suggesting that distributing operations while standardizing compliance interfaces can improve resilience and adoption \cite{Papagiannidis2025RAIGovernance,ISO42001_2023}. This enables global scaling without centralizing all authority, while still maintaining consistent documentation and risk-management expectations across the ecosystem \cite{EUAIAct2024,NISTAI6001_2024}.

\section{Human-AI Interaction and Institutional Redesign}

The transition from traditional university structures to AI-native knowledge ecosystems fundamentally restructures the relationship between human cognition and machine computation in scholarly work. While preceding sections have detailed the architectural, economic, and governance layers of the HikmaTech model, the viability of Autonomous Knowledge Institutions ultimately depends on how effectively human researchers interact with AI infrastructure in day-to-day knowledge production. This section examines the cognitive, professional, and ethical dimensions of human-AI collaboration within the HikmaTech framework.

As AI systems assume structured roles previously performed by institutional staff i.e., literature synthesis, drafting, review simulation, and compliance checking; researchers experience a fundamental shift in cognitive labor. Rather than executing high-friction procedural tasks, scholars are repositioned as intellectual directors who provide creative vision, critical judgment, and normative oversight. This reallocation of cognitive effort, commonly referred to as cognitive offloading, carries both productivity benefits and risks related to skill atrophy and over-reliance on automated outputs \cite{RISKO2016676}.

Consequently, the traditional role of the professor, as simultaneously a researcher, teacher, administrator, and gatekeeper; requires reconceptualization within AI-augmented institutions. The delegation of routine scholarly labor to AI agents raises critical questions about what constitutes irreducibly human intellectual contribution and where institutional authority should reside. Defining clear human oversight thresholds becomes essential to ensure that AI augmentation enhances rather than erodes scholarly rigor and intellectual accountability.

This section proceeds as follows. Section ~\ref{cognitive_scholarship} examines cognitive offloading mechanisms and their implications for augmented scholarship. Section~\ref{redefining_role} analyzes how the professorial role is redefined within AI-native institutional architectures. Section~\ref{human_oversight} proposes a tiered framework for human oversight thresholds across the scholarly pipeline. Section~\ref{ethical_human} addresses the ethical principles and governance requirements necessary for responsible human-AI collaboration in knowledge production.

\subsection{Cognitive Offloading and Augmented Scholarship}
\label{cognitive_scholarship}

Cognitive offloading refers to the use of external actions or tools to reduce the internal cognitive demands of a task \cite{RISKO2016676}. In traditional scholarship, researchers have long relied on notebooks, citation managers, calculators, and search engines to externalize information storage and retrieval. However, the integration of generative AI into scholarly workflows represents a qualitative shift in the nature and scale of cognitive offloading. Large Language Models (LLMs) now enable researchers to offload not merely memory and retrieval functions but higher-order cognitive processes including literature synthesis, argument structuring, data interpretation, and manuscript drafting \cite{bommasani2021opportunities}.

This expanded offloading capacity can be understood through the lens of the extended mind thesis, which argues that cognitive processes are not confined to the brain but extend into the environment through coupled systems of internal and external resources \cite{clark1998extended}. Within the HikmaTech architecture, AI agents function as persistent cognitive extensions of the researcher; an AI-Librarian synthesizes literature dynamically, an AI-Methodologist validates experimental designs, and an AI-Reviewer simulates critical peer review feedback. These are not passive storage devices but active computational partners embedded in the research workflow, effectively forming a tightly coupled human-AI cognitive system.

From the perspective of cognitive load theory, this redistribution of effort carries significant implications \cite{sweller2011cognitive}. By offloading extraneous and procedural cognitive load, such as, formatting, compliance checking, and citation management, onto AI pipelines, researchers can allocate greater working memory resources to intrinsic cognitive demands: formulating novel hypotheses, interpreting ambiguous results, exercising ethical judgment, and making creative conceptual leaps. In this sense, AI-augmented scholarship does not diminish the cognitive engagement of the researcher; rather, it restructures it toward higher-order intellectual tasks that require distinctly human capacities.

However, the risks of excessive cognitive offloading in AI-augmented environments must be carefully examined. Empirical evidence indicates a significant negative correlation between frequent AI tool usage and decline in critical thinking abilities, mediated by increased cognitive offloading behavior \cite{gerlich2025ai}. When researchers delegate not only procedural but also evaluative and analytical tasks to AI systems, they risk a progressive erosion of the very skills that underpin scholarly competence, a phenomenon described as metacognitive laziness \cite{breaden2025internationalisation}. Over time, habitual reliance on AI-generated syntheses may attenuate a researcher's capacity for independent literature evaluation, methodological critique, and intellectual vigilance.

The distinction between productive and counterproductive offloading is therefore critical. Productive cognitive offloading involves the strategic delegation of well-defined, automatable subtasks to AI systems while the researcher retains active metacognitive oversight; monitoring outputs, verifying claims, and exercising normative judgment over the scholarly product. Counterproductive offloading, by contrast, occurs when delegation becomes passive consumption: the researcher accepts AI-generated outputs without critical evaluation, effectively ceding intellectual authority to the machine. The boundary between augmentation and dependency is not fixed; it shifts with the design of the human-AI interface, the transparency of AI outputs, and the disciplinary training of the researcher.

Within the HikmaTech framework, several architectural mechanisms are designed to promote productive offloading while mitigating dependency risks. First, the AI-Orchestrated Scholarly Pipeline structures human-AI interaction as a series of explicit checkpoints, requiring human validation at each stage of manuscript generation, review, and revision. Second, the provenance and verification layer ensures that all AI-generated content is traceable through AI Digital Object Identifiers (AIDOIs) and lineage records, making the locus of human versus machine contribution transparent and auditable. Third, structured revision cycles are designed to elicit active researcher engagement, AI-generated drafts are presented alongside flagged uncertainties, alternative formulations, and explicit confidence indicators, compelling the researcher to exercise evaluative judgment rather than passively accept outputs.

Augmented scholarship, as operationalized in HikmaTech, thus represents a deliberate cognitive architecture: one that amplifies human intellectual capacity through AI-mediated offloading while embedding structural safeguards against the atrophy of critical thinking and intellectual autonomy. The goal is not to minimize human cognitive effort but to redirect it, from low-level procedural labor toward the high-level intellectual leadership that defines meaningful scholarly contribution.

\subsection{Redefining the Role of the Professor}
\label{redefining_role}

The traditional professor role integrates multiple functions within a single individual: researcher, teacher, mentor, administrator, peer reviewer, and disciplinary gatekeeper \cite{macfarlane2011professors}. This bundled model emerged from the Humboldtian university, where faculty served as both producers and validators of knowledge within centralized institutional structures \cite{ash2006bachelor}. However, as AI systems increasingly assume structured roles in literature synthesis, manuscript drafting, review simulation, and compliance verification, the functional boundaries of the professorial role require fundamental reconfiguration.

Within the HikmaTech framework, AI agents perform tasks historically distributed across junior researchers, editorial assistants, and administrative staff. The AI-Librarian conducts continuous literature mapping, the AI-Methodologist validates experimental designs, and the AI-Reviewer generates structured critical feedback. This redistribution does not eliminate the professor but unbundles the role into its constituent functions, elevating some while delegating others. The professor transitions from a knowledge producer who personally executes all stages of the research pipeline to an \textit{intellectual director}, a role centered on intellectual leadership, creative vision, ethical oversight, and normative judgment \cite{brynjolfsson2014second}.

This shift parallels broader labor market transformations driven by automation. Routine cognitive tasks such as formatting, citation management, initial literature screening, and compliance documentation---are increasingly automatable, while non-routine tasks requiring contextual reasoning, value judgment, and interpersonal trust remain distinctly human \cite{autor2015there}. In AI-native institutions, professorial value concentrates in precisely these non-automatable capacities: identifying meaningful research questions, interpreting ambiguous findings, mentoring emerging scholars, and exercising ethical governance over AI-generated outputs.

Critically, this redefinition also transforms pedagogical responsibilities. Rather than primarily transmitting domain knowledge that is a function increasingly supplemented by AI tutoring systems and adaptive learning platforms-, professors in AKI environments serve as \textit{metacognitive coaches}: training students to critically evaluate AI outputs, detect hallucinations, verify provenance, and maintain intellectual autonomy in human-AI collaborative workflows \cite{luckin2016intelligence}. The capacity to work \textit{with and against} AI systems becomes a core scholarly competency that professors must both model and cultivate.

However, this role transformation carries risks. Faculty resistance may emerge from perceived threats to professional identity and autonomy \cite{adewusi2025ai}. Institutions that implement AI infrastructure without clearly articulating the elevated value of human intellectual leadership risk demoralizing faculty and accelerating disengagement. Successful redefinition therefore requires institutional recognition that AI augmentation increases, rather than diminishes, the strategic importance of the professorial role, provided that role is explicitly reoriented toward the higher-order functions that AI cannot replicate.

\subsection{Human Oversight Thresholds}
\label{human_oversight}
Not all stages of the scholarly pipeline carry equal intellectual risk, and consequently, not all stages require the same degree of human involvement. The design of effective human-AI collaboration in knowledge production requires a principled framework for determining where human oversight is essential and where AI autonomy can safely operate. Drawing on established models of human-AI interaction \cite{parasuraman2000automation}, this subsection proposes a tiered oversight framework adapted to the AI-orchestrated scholarly pipeline within HikmaTech.

Parasuraman, Sheridan, and Wickens identified four functional classes in which automation can be applied at varying levels: information acquisition, information analysis, decision and action selection, and action implementation \cite{parasuraman2000automation}. Extending this taxonomy to scholarly workflows, we classify pipeline stages into three oversight tiers based on their intellectual sensitivity and the consequences of undetected error.

\textbf{Tier 1 (Full AI Autonomy: Human Monitoring):} Tasks that are procedural, well-defined, and low in intellectual risk. These include bibliographic formatting, citation cross-referencing, compliance template generation, metadata structuring, and initial dataset ingestion. Errors at this tier are readily detectable and correctable. AI operates autonomously, with human oversight limited to periodic auditing of outputs.

\textbf{Tier 2 (AI-Assisted: Human Validation Required):} Tasks that involve substantive intellectual content but operate within structured parameters. These include literature synthesis, structured manuscript drafting, statistical analysis reporting, and AI-simulated peer review. At this tier, AI generates outputs that must be explicitly reviewed and approved by a human researcher before advancing in the pipeline. The human role is evaluative: assessing accuracy, coherence, and alignment with research intent.

\textbf{Tier 3 (Human-Led: AI Advisory Only):} Tasks that involve high intellectual stakes, normative judgment, or irreversible consequences. These include hypothesis formulation, ethical review, interpretation of ambiguous or contested findings, final authorship decisions, and governance determinations. AI may provide structured recommendations, summaries, or risk flags, but the human researcher retains full decisional authority. At this tier, AI functions strictly as an advisory instrument.

This tiered model operationalizes the principle that oversight intensity should scale with intellectual risk \cite{holzinger2025human}. It also addresses the well-documented problem of automation bias i.e., the tendency for human operators to defer uncritically to automated recommendations \cite{parasuraman2010complacency}. By architecturally enforcing validation checkpoints at Tier 2 and decisional authority at Tier 3, HikmaTech reduces the likelihood that researchers passively accept AI outputs in high-stakes contexts.

Importantly, these thresholds are not static. As AI capabilities mature and verification mechanisms improve, specific tasks may migrate between tiers. The EU AI Act's risk-based regulatory framework provides a relevant governance parallel, mandating that high-risk AI systems incorporate meaningful human oversight with the capacity to override automated decisions \cite{EUAIAct2024}. HikmaTech's tiered model aligns with this regulatory logic, embedding compliance-ready oversight structures directly into the research pipeline.

\subsection{Ethical Human-AI Collaboration}
\label{ethical_human}
The integration of AI as institutional infrastructure in knowledge production raises ethical questions that extend beyond conventional technology ethics. When AI systems function not as passive tools but as active participants in scholarly workflows which include drafting manuscripts, simulating peer review, and flagging compliance issues, the ethical framework governing their use must address the distribution of intellectual responsibility, the preservation of human autonomy, and the integrity of the knowledge produced.

Floridi's unified framework for AI ethics identifies five core principles: beneficence, non-maleficence, autonomy, justice, and explicability \cite{floridi2023ethics}. Applied to the HikmaTech context, these principles translate into specific operational requirements. Beneficence demands that AI augmentation genuinely enhance the quality and reach of scholarship rather than merely accelerate output. Non-maleficence requires that AI systems do not introduce systematic distortions through hallucination, bias propagation, or erasure of minority perspectives, into the scholarly record. Autonomy mandates that human researchers retain meaningful decisional control over the intellectual direction and normative commitments of their work. Justice requires equitable access to AI-augmented institutional capacity, ensuring that HikmaTech does not replicate existing inequalities between well-resourced and under-resourced scholars. Explicability demands that AI-generated contributions be transparent, traceable, and subject to external scrutiny.

A central ethical challenge in human-AI collaboration is the problem of \textit{responsibility diffusion}. In traditional scholarship, individual researchers bear clear accountability for the claims they publish. When AI systems contribute substantially to literature synthesis, argument construction, or data interpretation, the locus of responsibility becomes distributed across human and machine agents. This diffusion risks creating accountability gaps where errors are attributed to "the AI" rather than to identifiable human decisions \cite{coates2025governing}. The HikmaTech framework addresses this through its provenance layer: AI Digital Object Identifiers (AIDOIs) and lineage tracking create auditable records of which components were human-authored, which were AI-generated, and which were collaboratively produced. This architectural transparency enables what may be termed \textit{traceable accountability}---responsibility that can be reconstructed post hoc through verifiable contribution records.

A second ethical imperative concerns the preservation of \textit{intellectual autonomy}. AI systems trained on large corpora inevitably encode dominant perspectives, mainstream methodologies, and prevailing disciplinary norms. Researchers who rely heavily on AI-generated syntheses risk converging toward homogenized intellectual outputs that reflect training data distributions rather than independent scholarly judgment \cite{bender2021dangers}. Ethical human-AI collaboration therefore requires mechanisms that actively support intellectual diversity: presenting alternative framings, flagging underrepresented perspectives, and ensuring that AI-generated recommendations do not foreclose the researcher's capacity for dissent, reinterpretation, or creative departure from established paradigms.

Third, the ethical governance of human-AI collaboration must be embedded institutionally rather than left to individual discretion. Researchers operating under time pressure and publication incentives may default to minimal engagement with AI outputs, effectively ceding intellectual authority without conscious choice. The HikmaTech architecture mitigates this through structural safeguards: mandatory human validation checkpoints at critical pipeline stages, bias auditing protocols, and governance frameworks that explicitly allocate oversight responsibilities. These mechanisms align with the EU AI Act's requirement that high-risk AI systems incorporate effective human oversight as a regulatory obligation rather than a voluntary practice \cite{EUAIAct2024}.

Ultimately, ethical human-AI collaboration in knowledge production is not a static set of rules but a dynamic governance challenge. As AI capabilities evolve, ethical frameworks must adapt correspondingly, recalibrating oversight thresholds, updating transparency requirements, and revisiting the boundaries of permissible automation. The goal is not to constrain AI-augmented scholarship but to ensure that it operates within a normative architecture that preserves human intellectual agency, distributes accountability clearly, and sustains the intellectual integrity upon which scholarly trust depends.

\section{Comparative Institutional Analysis}

\subsection{Traditional Universities vs HikmaTech}

\subsubsection{Institutional Governance, Legitimacy, and Identity}
Traditional universities are rooted in centralized governance structures characterized by hierarchical authority, accreditation regimes, and bureaucratic oversight. The Humboldtian model institutionalized the unity of research and teaching within a state-recognized framework, embedding legitimacy in formal credentials and institutional affiliation \cite{anderson2004european} \cite{scott2006mission}. Over time, universities evolved into administratively complex systems governed by quality assurance mechanisms, funding dependencies, and regulatory compliance structures \cite{marginson2016worldwide}. Legitimacy is sustained through accreditation and degree-granting authority, where credentials function as labor-market signals of competence \cite{collins2011credential}.

HikmaTech proposes a decentralized alternative grounded in AI-native infrastructure. Rather than relying on accreditation or campus-based authority, it embeds trust within technological mechanisms such as AI Digital Object Identifiers (AIDOIs),  lineage tracking, and machine-verifiable provenance. The authority shifts from institutional affiliation to traceable intellectual contribution. Governance becomes protocol-based rather than bureaucracy-based. Faculty roles are similarly reconfigured: while traditional professors serve as primary producers and gatekeepers of knowledge, HikmaTech positions AI as institutional infrastructure performing drafting, review simulation, and workflow coordination, with humans retaining ethical oversight and intellectual direction. This aligns with theories of cognitive offloading and AI-augmented knowledge work \cite{clark1998extended} \cite{brynjolfsson2014second}.

\subsubsection{Knowledge Production and Scalability}
Conventional universities operate within extended publication cycles, where peer review and conference processes may span months or years \cite{bjork2013publishing}. Although rigorous in its deliberation, this model faces limitations in speed and scalability.

HikmaTech introduces AI-orchestrated scholarly pipelines that can compress research cycles through automated drafting, structured review, and rapid revision workflows. AI functions not as a tool, but as embedded institutional staff, shifting scalability from faculty-limited throughput to AI-augmented production. Table \ref{tab:trad_uni_and_hikmatech_comparison} 1 below shows a comparative summary of Traditional Universities and HikmaTech across various dimensions.

\begin{table}
    \centering
    \renewcommand{\arraystretch}{1.2}
    \caption{A comparative summary of Traditional Universities and HikmaTech}
    \label{tab:trad_uni_and_hikmatech_comparison}
    \begin{tabularx}{\columnwidth}{|l|X|X|}
        \hline
        \textbf{Dimension} & \textbf{Traditional Universities} & \textbf{HikmaTech} \\
        \hline
        Governance & Centralized, hierarchical & Protocol-driven, decentralized \\
        \hline
        Legitimacy & Degree-based accreditation & Contribution-based verification \\
        \hline
        Knowledge Speed & Months to years & Weeks via AI compression \\
        \hline
        AI Role & Support tool & Institutional infrastructure \\
        \hline
        Scalability & Faculty-limited & AI-augmented \\
        \hline
    \end{tabularx}
\end{table}

\subsection{MOOCs and EdTech Platforms vs AKIs}

\subsubsection{Platformization of Education}

Massive Open Online Courses (MOOCs), pioneered by platforms such as Coursera, edX, and Udacity, have emerged as scalable alternatives to campus-based instruction. These platforms democratized access to elite curricula but retained centralized content production models \cite{pappano2012year} \cite{meet2021trends}.
EdTech platforms mainly focus on content delivery and certification rather than autonomous knowledge creation. Learners consume pre-designed curricula, complete assessments, and receive platform-issued credentials or micro-certificates.
Conversely, Autonomous Knowledge Institutions (AKIs) are not content delivery systems but AI-enabled micro-institutions capable of generating, validating, and disseminating original scholarship.

\subsubsection{Production vs Consumption Paradigm}

MOOCs operate within a consumption-oriented educational model. Learners access standardized courses designed by established institutions. Even when peer interaction exists, knowledge production remains institutionally centralized.
AKIs invert this logic. Individuals or small collectives, supported by AI-native pipelines, can function as self-contained research entities. AI assists in data analysis, manuscript generation, review simulation, and archival publication. Rather than enrolling in institutions, people instantiate them. This marks a transition from platform-mediated learning to AI-mediated institutional autonomy.

\subsubsection{Structural Comparison}

Table \ref{tab:mooc_aki_comparison} presents a comparative structural overview of MOOCs/EdTech platforms and Autonomous Knowledge Institutions (AKIs), highlighting their differences in terms of institutional logics, governance mechanisms, and intellectual orientations.

\subsection{Open Science vs AI-Orchestrated Science}

Open Science encourages transparency, accessibility, and collaboration throughout the research process. It supports open access publishing, open data repositories, open peer review, and reproducibility standards to democratize knowledge creation \cite{fecher2013open} \cite{vicente2018open}. Efforts such as open repositories and preprint platforms aim to lower paywalls and speed up dissemination, upholding human-centered peer review. The core principles of Open Science are based on intellectual transparency and collective verification.

In contrast AI-orchestrated science, embeds artificial intelligence into the research process itself, automating steps such as hypothesis creation, data analysis, manuscript writing, and parts of the peer review process. Instead of simply sharing results openly, it redefines the way knowledge is generated. AI tools can accelerate the review of the literature, identify trends in large datasets, and simulate peer review feedback, thus shortening the research timeline \cite{bender2021dangers} \cite{van2023chatgpt}.

While Open Science emphasizes openness of outputs and processes, AI-Orchestrated Science emphasizes automation and computational augmentation of cognition. The former improves accessibility; the latter transforms production capacity. However, AI-driven workflows raise concerns about hallucination, bias propagation, and reduced human intellectual scrutiny \cite{bender2021dangers}. Thus, Open Science and AI-Orchestrated Science address different dimensions of reform, transparency versus infrastructural transformation, though they may ultimately converge in hybrid governance models.

\begin{table}
\centering
    \caption{Comparison between MOOCs/EdTech and Autonomous Knowledge Institutions (AKIs)}
    \renewcommand{\arraystretch}{1.2}
    \begin{tabularx}{\columnwidth}{|l|X|X|}
    \hline
    \textbf{Aspect} & \textbf{MOOCs / EdTech} & \textbf{Autonomous Knowledge Institutions (AKIs)} \\
    \hline
    Primary Function & Course delivery & Knowledge production \\
    \hline
    Authority & Platform-centered & Creator-centered \\
    \hline
    Credentialing & Platform certificates & Verifiable scholarly output \\
    \hline
    Governance & Corporate/platform control & Decentralized protocol governance \\
    \hline
    User Role & Learner & Autonomous researcher \\
    \hline
    \end{tabularx}
    \label{tab:mooc_aki_comparison}
\end{table}

\begin{figure*}[h]
  \centering
  \includegraphics[width=\linewidth]{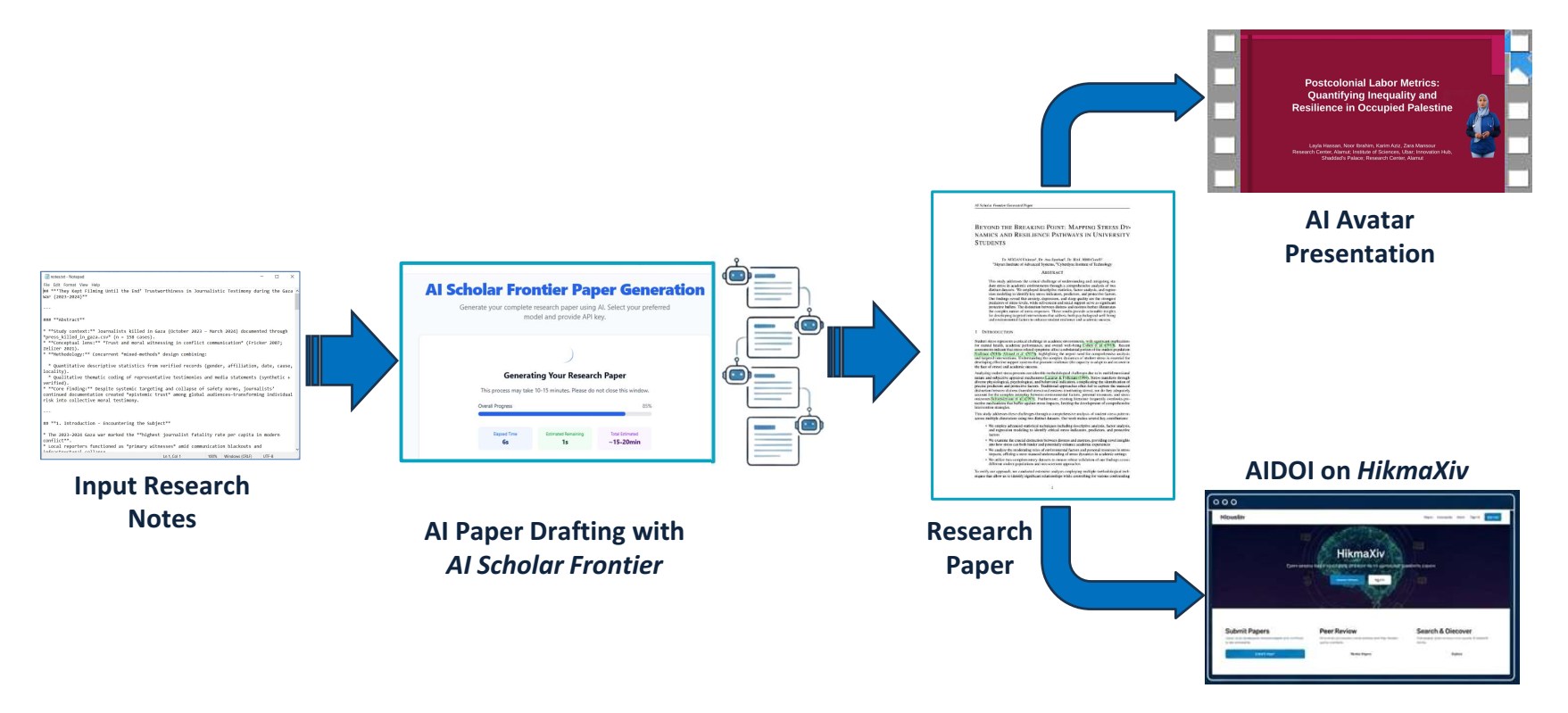}
  \caption{Paper Generation Workflow in \textit{AI Scholar Frontier} Platform.}
  \label{fig 4: paper workflow}
\end{figure*}

\subsection{Centralized Accreditation vs Decentralized Legitimacy}

Centralized accreditation has historically served as the primary mechanism for institutional legitimacy in higher education. State charters, accreditation agencies, and recognized degree-granting authorities provide standardized quality assurance and signal institutional credibility \cite{eaton2015overview}. Degrees serve as credentials for the labor market  and markers of intellectual authority \cite{collins2011credential}. This model relies on hierarchical oversight and institutional continuity.

Decentralized legitimacy, in contrast, shifts authority from institutional endorsement to verifiable contribution. Digital credentials, blockchain-based verification systems, and transparent scholarly provenance mechanisms enable alternative forms of trust that are not dependent on centralized bodies \cite{grech2017blockchain}. In AI-native ecosystems, legitimacy may emerge from traceable authorship histories, version control records, and machine-verifiable research output rather than formal affiliation.

Although decentralized systems promise inclusivity and reduced gatekeeping, they raise governance challenges related to quality assurance, fraud prevention, and recognition by labor market. The central tension lies between historically stable accreditation frameworks and emerging protocol-based legitimacy models. The long-term viability of decentralized legitimacy will depend on institutional acceptance, regulatory adaptation, and cross-sector validation mechanisms.

\section{Case Studies and Experimental Deployments}

\subsection{AI-Orchestrated Conference Compression}

Several experimental systems demonstrate the feasibility of AI-orchestrated conference compression in diverse deployment contexts. The AMI meeting corpus enabled the development of comprehensive multimodal pipelines that integrate capture, speech recognition, segmentation, and summarization for automated meeting analysis \cite{Renals2011AutomaticAO}. Building on this foundation, an LSTM-based joint attention editor has been deployed for recording multi-camera meetings, validated through a 22-participant user study showing that learned editing policies matched the expert quality while increasing the variety of camera views \cite{wu2020joint}.

Production-ready systems have emerged with quantifiable performance metrics. A hybrid T5+BART two-stage abstractive summarizer achieved ROUGE-1 scores of 49.3\%, ROUGE-2 of 26.8\%, and ROUGE-L of 45.7\% on the AMI corpus, outperforming single-model baselines while being packaged with scalable web infrastructure for real-world deployment \cite{patel2023online}. ProMETheus integrated speaker recognition, automatic speech recognition, extractive summarization, and sentiment analysis, demonstrating robust performance in real-world multi-speaker meeting datasets \cite{liu2018prometheus}.

Human-in-the-loop approaches address the quality-control challenge. The Minuteman system of Kirstein et al.  provides live transcripts with collaborative editing capabilities, tested in varied settings to explore user strategies for error correction and cognitive load reduction \cite{kirstein2024tell}. 

\textit{SmartMeeting} implements a mobile pipeline that combines key phrase extraction, abstract minute generation, and emotion-filtered action-item detection, validated in real meeting audio against baseline algorithms \cite{oliveira2025automacao}. 

These deployments collectively demonstrate that AI-orchestrated compression systems can achieve production-grade performance while accommodating human oversight requirements.

\begin{figure*}[h]
  \centering
  \includegraphics[width=\linewidth]{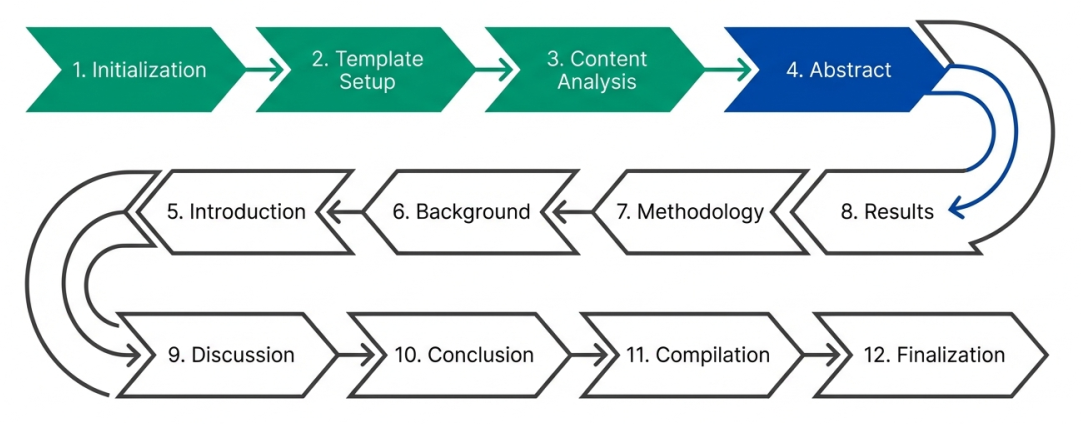}
  \caption{Section-by-Section Paper Generation Cycle Stages in \textit{AI Scholar Frontier} Platform.}
  \label{fig 5: paper gen cycle stages}
\end{figure*}

\subsection{AI Scholar Frontier Implementation}

The \textit{AI Scholar Frontier} represents the HikmaTech operational layer responsible for orchestrating the end-to-end lifecycle of AI-assisted scholarly production. The system integrates automated literature discovery, structured manuscript generation, citation validation, and workflow management within a unified research pipeline as shown in Figure \ref{fig 4: paper workflow}. Building upon advances in Large Language Models and foundation model architectures, the platform enables automated synthesis of domain knowledge while grounding the outputs in verified sources \cite{bommasani2021opportunities}. Retrieval-Augmented Generation (RAG) mechanisms connect the language model to curated scholarly databases and datasets, reducing the risk of hallucination and ensuring traceable evidence chains \cite{lewis2020retrieval}. The implementation also incorporates structured templates aligned with academic publishing conventions, allowing AI agents to generate section-aware manuscripts that integrate citations, figures, and structured argumentation as shown in Figure \ref{fig 5: paper gen cycle stages}.

Human oversight remains central to the \textit{AI Scholar Frontier} workflow. Expert reviewers supervise AI-generated drafts, validate methodological reasoning, and refine interpretations prior to publication. This hybrid architecture reflects the growing research on augmented intelligence systems, where human–AI collaboration improves productivity while maintaining intellectual control \cite{daugherty2024human}. By automating repetitive tasks such as literature synthesis, formatting, and citation verification, the platform significantly reduces the time required to produce high-quality research output while maintaining scholarly rigor. Initial deployments demonstrate that AI-assisted pipelines can accelerate the preparation of conference manuscripts and systematic reviews without compromising transparency or reproducibility.

\subsection{AI Scholar Health Pilot}

\textit{AI Scholar Health} represents a domain-specific implementation of the HikmaTech architecture within the healthcare and biomedical research ecosystem. The pilot focuses on transforming fragmented sources of clinical knowledge into structured, evidence-based insights accessible to healthcare professionals and researchers. Modern healthcare systems generate large volumes of heterogeneous data, including electronic health records, clinical guidelines, biomedical literature, and diagnostic reports, creating challenges to integration and interpretation \cite{topol2019high}. AI-driven knowledge synthesis systems can help clinicians extract relevant information and present validated summaries of clinical evidence.

Within the \textit{AI Scholar Health} pilot, the platform integrates biomedical literature mining with clinical data standards such as interoperable health information frameworks. Natural language processing and knowledge graph techniques enable the automated extraction of relationships between diseases, treatments, and results from scientific publications \cite{hogan2021knowledge}. These insights extracted are then validated against trusted medical guidelines to ensure reliability and reduce the risk of misinformation. The system-generated decision support output is presented with transparent citations and evidence hierarchies, aligned with best practices in clinical decision support systems \cite{sutton2020overview}. The pilot demonstrates the potential of AI-orchestrated knowledge pipelines to accelerate clinical research synthesis while maintaining rigorous verification protocols.

\begin{figure*}[h]
  \centering
  \includegraphics[width=\linewidth]{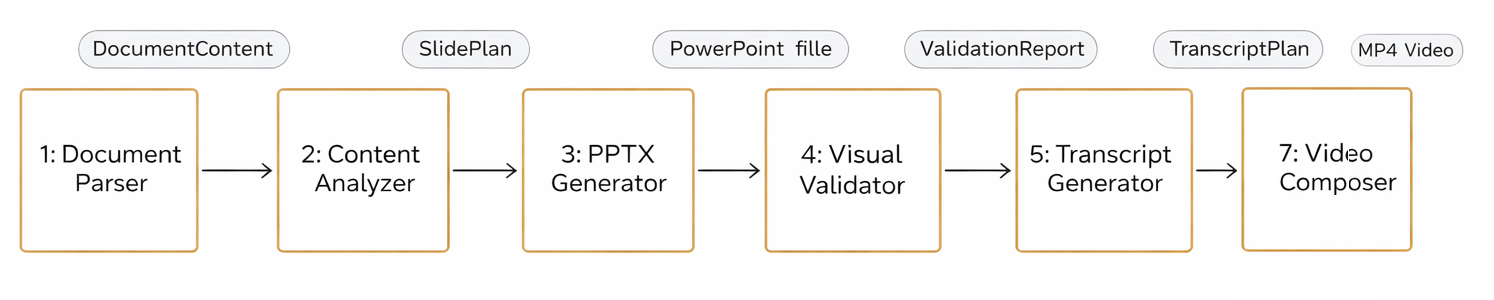}
  \caption{Course generation pipeline for \textit{HikmaProf} AI-assisted Learning Management Platform.}
  \label{fig 7: hikmaprof pipeline}
\end{figure*}

\subsection{HikmaProf: AI-Assisted Personalized Education Platform}

\textit{HikmaProf} represents the educational deployment of the HikmaTech ecosystem, designed to demonstrate how AI-orchestrated scholarly infrastructures can extend beyond research production into teaching, learning, and knowledge dissemination. The platform functions as an AI-assisted education system that integrates automated content generation, adaptive learning pathways, and AI-driven tutoring within a unified pedagogical framework. The goal is to improve learning quality, scalability, and accessibility while maintaining human academic oversight. Within the HikmaTech architecture, \textit{HikmaProf} serves as a downstream application layer that transforms structured scholarly knowledge into personalized educational experiences for students and professionals.

The platform leverages the output of the HikmaTech scholarly pipeline, including structured research artifacts, verified datasets, and AI-generated manuscripts, to automatically generate educational materials such as lecture notes, AI-avatar lectures, assignments, and assessment modules aligned with defined learning objectives as shown in Figure \ref{fig 7: hikmaprof pipeline}. This approach reflects emerging trends in generation of AI-supported content for education, where generative AI models can assist instructors in producing course materials while maintaining human validation and pedagogical control \cite{luckin2016intelligence, holmes2019artificial}. By converting research output into pedagogically structured learning resources, \textit{HikmaProf} significantly reduces course preparation time while ensuring that the educational materials remain aligned with current scientific knowledge.

A central component of proposed \textit{HikmaProf} architecture is its adaptive learning engine, which applies machine learning models to analyze student interactions, performance patterns, and engagement signals. Based on these signals, the system dynamically adjusts learning pathways, recommends additional materials, and provides targeted exercises to address individual knowledge gaps. Such adaptive learning technologies have been shown to improve student engagement and learning outcomes by tailoring educational experiences to individual learning needs \cite{duval2011attention, roll2016evolution}. \textit{HikmaProf} also  incorporates AI-assisted tutoring through conversational agents capable of guiding students through problem-solving tasks and providing immediate formative feedback, reflecting the growing role of intelligent tutoring systems in modern digital education \cite{vanlehn2011relative}.

To ensure a responsible deployment, \textit{HikmaProf} integrates governance and verification mechanisms derived from the broader HikmaTech framework. All educational content generated within the system is linked to traceable scholarly sources and verified knowledge repositories. Metadata, provenance tracking, and version control mechanisms enable instructors to audit how educational materials were generated and modified. These transparency mechanisms address growing concerns regarding reliability, hallucination risks, and accountability in AI-generated educational content \cite{floridi2018ai4people}.

Initial pilot deployments of \textit{HikmaProf} have focused on higher education environments where scalable teaching solutions are required to accommodate expanding student populations and interdisciplinary curricula. Early experimental implementations include AI-generated lecture modules, adaptive problem-based learning environments, and AI-avatar delivery of technical lectures. Preliminary evaluations suggest that such AI-supported systems can significantly reduce instructor workload while increasing student access to personalized academic support.

Within the broader HikmaTech vision, \textit{HikmaProf} demonstrates how AI-driven knowledge infrastructures can extend beyond research automation to transform educational systems. By linking verified scholarly knowledge pipelines with adaptive learning technologies, the platform illustrates a practical pathway toward AI-native universities in which research production, knowledge verification, and education operate within a single integrated intelligent ecosystem.

\section{Risks, Limitations, and Governance Challenges}

\subsection{intellectual Risk and Over-Automation}
Implementing AI as a core component of Autonomous Knowledge Institutions poses notable intellectual risks, particularly regarding the trustworthiness and verifiability of AI-generated scholarly work. Large Language Models (LLMs) and generative AI are susceptible to hallucinations, creating believable yet false or fabricated information that threatens the integrity of scholarly knowledge \cite{jain2025rethinking}. These issues are exacerbated by the opacity of deep learning models, which makes it difficult to trace the origins of specific claims or to identify errors in AI-generated content.

Over-automation poses a specific concern; the risk of becoming overly dependent on AI for tasks that require subtle human judgment. This can lead to automation bias, in which people prefer machine-generated suggestions over conflicting information from non-automated sources \cite{owidi2025darkside}. When researchers delegate important cognitive and evaluative roles to AI without sufficient oversight, this may lead to cognitive offloading, thereby weakening critical scholarly skills \cite{jain2025rethinking}. This loss of skills is especially worrisome in fields that rely heavily on expert knowledge and require years of training and experience.
Recent empirical evidence shows that practitioners are aware of these risks. \cite{luo2025exploring} observed that instructional designers have serious concerns about quality and reliability when using generative AI, often limiting its use to low-stakes tasks like brainstorming instead of core knowledge creation. Likewise, \cite{machado2025intelig} cautions that AI adoption in academia is advancing faster than institutional safeguards are being developed, suggesting that AI systems should be designed to enhance rather than replace human judgment. Table \ref{tab:ai_risk_framework} demonstrates the risk mitigation framework.

\begin{table}
    \centering
    \caption{AI Risk Mitigation Framework}
    \renewcommand{\arraystretch}{1.2}
    \begin{tabularx}{\columnwidth}{|l|X|X|}
        \hline
        \textbf{Risk Category} & \textbf{Manifestation} & \textbf{Mitigation Strategy} \\
        \hline
        Hallucination & Fabricated citations, false claims & Multi-stage verification, cryptographic provenance \\
        \hline
        Automation bias & Uncritical acceptance of AI outputs & Human-in-the-loop review protocols \\
        \hline
        Cognitive Overreliance & Loss of critical evaluation capacity & Mandatory human oversight checkpoints \\
        \hline
        Opacity & Inability to trace reasoning & Explainable AI architectures, audit trails \\
        \hline
    \end{tabularx}
    \label{tab:ai_risk_framework}
\end{table}

The feasibility of AI-driven knowledge institutions depends on the implementation of robust mechanisms to detect and correct intellectual errors while preserving human agency in scholarly decision-making. This requires not only technical solutions but a fundamental re-conceptualization of the human-AI division of labor in knowledge work \cite{bittle2025generative}.

\subsection{Academic Integrity Concerns}

Generative AI fundamentally challenges established norms and practices of academic integrity, particularly with regard to authorship attribution, plagiarism detection, and the transparency of intellectual contributions. Traditional frameworks assume that submitted work mainly results from the author's own mental effort; however, generative AI challenges this by creating advanced text that can obscure the true source and the degree of human intellectual input \cite{coates2025governing}.

Authorship ambiguity is a key issue when AI systems contribute substantially to a manuscript, whether by generating large sections, guiding analysis, or synthesizing the literature. Current standards don’t adequately recognize AI as more than just a tool, but as part of institutional infrastructure. \cite{luo2025exploring} report that practitioners openly worry about ownership and authorship issues with generative AI, highlighting how these concerns appear in real research settings. The traditional view of authorship, in which authors are fully responsible for accuracy and originality, becomes problematic as AI systems operate with greater independence \cite{shifaz2025double}.

Plagiarism detection mechanisms are similarly challenged. Traditional tools detect copied text from known sources, but generative AI can craft new content that rephrases or combines existing ideas without direct copying, making detection harder and increasing the risk of breaches of academic integrity. Even more troubling is synthetic plagiarism, where AI unintentionally reproduces memorized training data without proper credit, leading to intellectual property issues that both users and systems may not recognize \cite{bittle2025generative}.

\cite{owidi2025darkside} highlights the critical importance of clearly distinguishing appropriate from inappropriate uses of generative AI in scholarly work and advocates for structured training to minimize misuse and opacity. However, setting these boundaries is difficult when AI acts more as an institutional infrastructure than as a personal productivity tool. The HikmaTech model aims to address these issues through provenance tracking and verifiable contribution graphs, but doubts persist about whether technical measures can fully replace traditional trust-based academic integrity systems. The Table \ref{tab:ai_integrity_framework} lists down the academic integrity challenges in AI-augmented scholarship.

\begin{table}
\centering
\caption{Academic Integrity Challenges in AI-Augmented Scholarship}
\renewcommand{\arraystretch}{1.2}
    \begin{tabularx}{\columnwidth}{|l|X|X|X|}
        \hline
        \textbf{Integrity Dimension} & \textbf{Traditional Model} & \textbf{AI-Augmented Challenge} & \textbf{Proposed Solution} \\
        \hline
        Authorship & Direct human contribution & Ambiguous human-AI division & Contribution transparency protocols \\
        \hline
        Originality & Novel human-generated text & AI synthesis of existing work & AI digital object identifiers (AIDOIs) \\
        \hline
        Attribution & Manual citation practices & Automated literature synthesis & Cryptographic lineage tracking \\
        \hline
        Accountability & Individual author responsibility & Distributed human-AI accountability & Multi-agent responsibility frameworks \\
        \hline
    \end{tabularx}
    \label{tab:ai_integrity_framework}
\end{table}

Integrity challenges go beyond individual misconduct to encompass systemic questions regarding the nature of scholarly contributions in an AI-enhanced environment. \cite{sarin2024generative} contend that academic institutions need to create or update integrity policies that specifically address generative AI, acknowledging that traditional frameworks were developed for a time when human cognition was the sole source of scholarly work.

\subsection{Institutional Resistance}

The adoption of AI-driven Autonomous Knowledge Institutions (AKI) faces multi-layered resistance rooted in faculty skepticism, organizational barriers, and cultural inertia within traditional academic structures. At the faculty level, resistance stems from legitimate pedagogical, ethical, and practical concerns. \cite{adewusi2025ai} reports that faculty fear AI will diminish human interaction in teaching and displace core academic roles, while \cite{al2025governance} highlights widespread worries about data privacy breaches, algorithmic bias, and legal liabilities. These concerns are compounded by inadequate training and unequal access to infrastructure, leaving many faculty unprepared to integrate AI into their teaching and research practices \cite{adewusi2025ai}. Critically, faculty adoption depends on clear individual-level benefits with low implementation effort; tools that increase workload without visible gains are rejected despite institutional mandates \cite{barr2022digital}.

Organizational and governance obstacles constitute a second level of resistance. \cite{veseli2025perceptions} identify key factors for successful technology adoption in higher education, including: a well-defined strategic vision with visible support from top management; coherent governance structures with ethical guidelines; sufficient resources and technical skills; and effective advocates and organizational adaptability. The absence of these elements can lead to institutional stagnation. \cite{lopez2025bridging} highlights ongoing governance issues and unclear policies on AI's dual-use risks that hinder responsible and scaled adoption. Technical complexity, competing IT priorities, and limited budgets pose practical implementation challenges. Cultural resistance, rooted in academic politics and disciplinary norms, represents the deepest obstacle \cite{hutson2025adoption}. Successful AI integration depends on aligning with existing disciplinary practices and stakeholder expectations to gain legitimacy. Importantly, an institution’s digital maturity shapes resistance patterns; organizations with higher digital capacity experience fewer attitudinal barriers, indicating that resistance declines as technological competence broadens \cite{chugh2023implementing}.

\subsection{Global Equity and Access Considerations}

The HikmaTech model tackles long-standing inequalities in global knowledge creation by rethinking institutional access with AI-powered infrastructure. Conventional university systems maintain a hierarchical structure by concentrating resources among elite institutions, thereby limiting access for scholars in the Global South, independent researchers, and underrepresented groups \cite{marginson2016worldwide}. By supporting transformations from individuals to institutions through Autonomous Knowledge Institutions (AKIs), HikmaTech promotes democratized scholarly involvement. It does so by shifting gatekeeping tasks; typically labor-intensive—to AI management, thereby reducing dependence on traditional infrastructure and credential-based entry. This shift aligns with Open Science ideals that prioritize transparency, accessibility, and collaborative knowledge development, thereby challenging traditional power structures \cite{fecher2013open} \cite{vicente2018open}. 

The distributed micro-university framework facilitates flexible alliances to tackle urgent global issues, such as pandemic response, climate change, and humanitarian crises, especially when local expertise exists outside traditional academic institutions. However, ensuring fair access requires addressing infrastructure gaps, including computational resources, internet connectivity, and AI literacy across regions. Additionally, the autonomous grant systems must incorporate bias mitigation strategies to avoid repeating past funding inequalities. Creating culturally inclusive, open-source foundational models and participatory governance via decentralized autonomous organizations are vital measures to prevent intellectual monopolies. Ultimately, HikmaTech's goal of global equity hinges on strategic choices that emphasize inclusivity, resource sharing, and recognition of diverse knowledge traditions beyond Western scholarly norms.

%*********************************************************
% SECTION XI: FUTURE RESEARCH DIRECTIONS
%*********************************************************
\section{Future Research Directions}

The introduction of HikmaTech and the Autonomous Knowledge Institution (AKI) model opens new frontiers in the study of digital scholarship, institutional design, and algorithmic governance. As AI-native infrastructure matures, several critical areas require further empirical and theoretical investigation to ensure these systems remain robust, equitable, and aligned with human values.

\subsection{AI-Native Accreditation Systems}

Current academic accreditation relies on periodic bureaucratic audits and historical prestige, which are incompatible with the high-frequency, decentralized nature of AKIs. Future research must explore the design of AI-native accreditation systems. This involves developing dynamic, algorithmic metrics that evaluate the real-time integrity, reproducibility, and impact of an AKI's output. Research should focus on how AI Digital Object Identifiers (AIDOIs) and cryptographic provenance graphs can be aggregated to create decentralized reputation scores that are resistant to manipulation, thereby replacing static institutional degrees with continuous, verifiable proof of competence.

\subsection{Autonomous Grant Allocation}

The traditional grant application and review process is notoriously slow, biased, and labor-intensive, often delaying critical scientific advancements. A promising future research direction is the development of autonomous grant allocation mechanisms. By leveraging the machine-readable repositories and dynamic citation graphs generated by HikmaTech, AI systems could proactively identify high-impact research trajectories and automatically disburse funding to AKIs via smart contracts. Studies must investigate the algorithmic design of these allocation models, focusing on mitigating historical funding biases and ensuring equitable distribution of resources across diverse global demographics.

\subsection{Self-Evolving Knowledge Institutions}

While the current HikmaTech model provides a programmable infrastructure for knowledge production, future iterations of AKIs may become "self-evolving." Research is needed to explore how AKIs can utilize machine learning to autonomously optimize their own operational protocols. For example, an AKI could dynamically adjust its peer-review simulation parameters based on the evolving state-of-the-art in a specific scientific domain, or automatically update its ethical guardrails in response to new regulatory frameworks (e.g., the EU AI Act). Understanding the limits and safety thresholds of institutional self-modification will be critical to preventing intellectual drift.

\subsection{Global AI Academic Governance}

The decentralization of knowledge production necessitates new frameworks for global academic governance. As AKIs proliferate, there is a risk of intellectual fragmentation or monopolization by the entities controlling the underlying foundational AI models and compute infrastructure. Future research must address the political economy of AI-driven science. This includes designing Decentralized Autonomous Organizations (DAOs) for academic governance, establishing international treaties for AI-generated intellectual property, and creating open-source, culturally diverse foundational models to ensure that the "University of the Future" serves as a global public good rather than a privatized commodity.

\section{Conclusion}

Knowledge production is shifting from centralized, bureaucratic universities toward programmable, AI-native ecosystems. Traditional institutions integrated research, teaching, and credentialing within geographically bounded structures, but struggle to adapt to digital acceleration and metric-driven governance. HikmaTech reconceptualizes the university as orchestrated infrastructure, combining AI agents, provenance systems, and human oversight into modular pipelines that enable Autonomous Knowledge Institutions (AKI).

In this model, legitimacy expands from institutional affiliation to verifiable intellectual contribution. Embedded provenance tracking and AI-assisted validation ground credibility in transparency and intellectual integrity rather than branding. 

Looking forward, academia may evolve into distributed, verification-driven knowledge ecosystems where AI operates as institutional infrastructure. HikmaTech provides a blueprint for scalable, trustworthy, and ethically governed scholarly systems beyond the constraints of legacy university structures. 

\section{Prototype Demonstration and Proceedings} 

The HikmaTech platform is available at \href{https://hikma.hbku.edu.qa/}{HIKMA Institute of Technology - AI Driven University of the Future} \cite{hikmatech2026} as shown in Figure \ref{fig 1:hikmatech platform}. The semi-autonomous platform for knowledge generation, verification, and dissemination can be accessed at \href{https://hikma.hbku.edu.qa/}{AI Scholar Frontier} \cite{hikma_ai_scholar_frontier}. The first international semi-autonomous conference experiment can be viewed at \href{https://hikma.hbku.edu.qa/hikma-2025-conference/}{HIKMA 2025 Conference} \cite{hikma2025conference}. The recorded presentations, opening ceremony, and panel discussions are available as a playlist on YouTube: \href{https://www.youtube.com/playlist?list=PLkbLB2E3H350-OaPEyqo1HF3lHqjpOcfS}{HIKMA Conference 2025} \cite{hikma2025_conference_video}. Finally, the world's first Open-access digital publishing platform for AI-generated academic papers is available at \href{https://hikma.hbku.edu.qa/hikmaxiv}{HikmaXiv} \cite{hikmaxiv2026}.

\bmhead{Acknowledgements}
We acknowledge the use of large language and multimodal models to assist with drafting, analysis, and editing. All outputs were verified and integrated by the authors to ensure accuracy and integrity.

\backmatter

\bmhead{Supplementary information}

If your article has accompanying supplementary file/s please state so here. 

Authors reporting data from electrophoretic gels and blots should supply the full unprocessed scans for key as part of their Supplementary information. This may be requested by the editorial team/s if it is missing.

Please refer to Journal-level guidance for any specific requirements.

\section{Declarations}

\section*{Funding}
This research did not receive any specific grant from funding agencies in the public, commercial, or not-for-profit sectors.

\section*{Data Availability}

The platforms and digital resources described in this study are publicly accessible. The HikmaTech platform is available at \url{https://hikma.hbku.edu.qa/}. The AI Scholar Frontier platform for semi-autonomous knowledge generation, verification, and dissemination can be accessed through the same portal. Information and outputs from the HIKMA 2025 semi-autonomous conference experiment are available at \url{https://hikma.hbku.edu.qa/hikma-2025-conference/}. Recorded conference presentations, the opening ceremony, and panel discussions are publicly available on YouTube at \url{https://www.youtube.com/playlist?list=PLkbLB2E3H350-OaPEyqo1HF3lHqjpOcfS}. AI-generated scholarly outputs and associated records are available through the open-access HikmaXiv repository at \url{https://hikma.hbku.edu.qa/hikmaxiv}. No additional datasets were generated or analyzed beyond the publicly accessible resources described above.

\section*{Clinical Trial Number}
Clinical trial number: not applicable.

\section*{Consent to Participate}
Consent to Participate declaration: not applicable.

\section*{Consent to Publish}
Written consent for publication was obtained from all keynote speakers prior to the creation and dissemination of AI-generated avatars and cloned voice presentations. No identifiable personal information of other individuals is included in this article.

\section*{Ethics Declaration}
Ethics declaration: not applicable.

\section*{Competing Interests}
The authors declare that they have no competing interests.

\section*{Materials Availability}

No physical materials were generated or used in this study. Digital materials associated with the HIKMA 2025 experiment are described in the Data Availability statement.

\section*{Author Contributions}

Zain Ul Abideen Tariq conceived the study, designed, developed and deployed the HikmaTech platform. Mahmood Al-Zubaidi contributed to HikmaTech scholarly knowledge generation workflow, visualization and dissemination. Uzair Shah contributed to software development and implementation of knowledge generation stage of the pipeline. Muhammet Hevesli contributed in implementing HikmaTech conferencing platform. Ahmed Sheikh contributed in implementing and refining HikmaTech AI education pipeline. Abdullah Abunada contributed towards developing HikmaTech knowledge verification artefacts. Marco Agus reviewed and co-supersvised the HikmaTech initiative. Mowafa Househ supervised the project, contributed to the conceptualization and methodology, secured institutional oversight. All authors read and approved the final manuscript.


\bibliography{sn-bibliography}% common bib file

\end{document}